\documentclass[journal]{IEEEtran}
\usepackage{amsmath}
\usepackage{amssymb}
\usepackage{graphicx}
\usepackage{xcolor}
\graphicspath{{./Figures/}} 
\DeclareGraphicsExtensions{.pdf,.jpg,.png,.jpeg}
\usepackage{float}

\usepackage{longtable}
\usepackage{array}
\usepackage{booktabs}
\usepackage{ragged2e}
\usepackage{url}
\usepackage[caption=false,font=footnotesize]{subfig}

\usepackage[
style=ieee,doi=false,isbn=false,url=false,eprint=false,maxnames=4
]{biblatex}
\begin{document}
	
\title{
Processing EAGLE-I outage data to extract resilience events and metrics
}

\author{Arslan Ahmad, Charlotte Wertz, Apsara Adhikari, Apoorva Narula, Suhyun Kim\\ Ian Dobson, Anamika Dubey, Feng Qiu, Yao Xie
\thanks{Support in part from PSerc project S110, NSF grants 2153163 and 2429602,  Iowa State University EPRC, and the U.S. Department of Energy, Office of Science, Office of Basic Energy Sciences, under Award Number DE-SC0026895
is gratefully acknowledged.}%
\thanks{Arslan Ahmad, Suhyun Kim, and Ian Dobson are with the Department of Electrical and Computer Engineering, Iowa State University, Ames, Iowa (e-mail: dobson@iastate.edu).}%
\thanks{Charlotte Wertz, Apsara Adhikari and Anamika Dubey are with the School of Electrical Engineering \& Computer Science, Washington State University, Pullman, Washington.}%
\thanks{Apoorva Narula and Yao Xie are with the H. Milton Stewart School of Industrial and Systems Engineering, Georgia Institute of Technology, Atlanta, Georgia.}%
\thanks{Feng Qiu is with Argonne National Laboratory, Lemont, Illinois.}%
}

\maketitle	

\begin{abstract}
The EAGLE-I (Environment for Analysis of Geo-Located Energy Information) dataset records the number of customers without power in each U.S. county every 15 minutes since 2014. 
It is the broadest public source for studying how the power grid performs during extreme weather, but its raw data cannot be used directly to define and study  resilience events. 
This paper presents a reproducible pipeline that turns raw EAGLE-I data into resilience events and event-level metrics. 
We document the problems in the data and their fixes, including format changes across years, invalid and duplicate records, and timing uncertainty. 
We propose a ranking metric that separates data collection gaps from genuine restorations, so that large events are not fragmented. 
We also identify two artifacts not reported in prior work, flatline periods and stuck periods, and give methods to detect them. 
Cleaned records are grouped into county events, and county events into multi-county events using both time and location. 
An Iowa example shows that these events match the footprint of storm reports, while time-only grouping merges unrelated outages across the state. 
Comparisons with detailed utility outage data and Energy Information Administration reports show that EAGLE-I reproduces the performance curves and customer hours of large events, but not the number of outages. 
The code and the processed dataset are publicly available.
\end{abstract}


\section{Introduction}
Large power outages in the United States are predominantly caused by weather \cite{ClimateCentral24, EOP13Resilience}. 
Quantifying how the grid performs during such events, and how quickly service is restored, is important and the core of resilience analysis. 
Reliability indices such as SAIDI and SAIFI are widely used to summarize routine interruptions. 
Resilience, in contrast, concerns system behavior under stress, and requires different analysis methods and metrics.
During severe weather outages share a common cause and compete for the same repair crews, so they cluster in time and space. 
Resilience analysis therefore requires grouping related outages into events and computing metrics for each event, such as customer hours, duration, restore rate, and nadir \cite{CarringtonPS21, ahmadSALEDI26}. 
Every such metric depends on how the events are defined and extracted from outage data.

Event extraction ideally needs outage data with fine temporal resolution and broad spatial coverage. 
Detailed utility outage records offer both, but they are proprietary and usually cover a single utility. 
The DOE-417 mandatory reports are public, but they cover only events affecting more than 50,000 customers or 300 MW of load loss, and they give only start and end times \cite{doe417}. 
The EAGLE-I (Environment for Analysis of Geo-Located Energy Information) dataset fills this gap. 
It records the number of customers without power in each U.S. county every 15 minutes, starting in 2014, by collecting data from utility outage websites \cite{BrelsfordSD24}. 
By 2022, it included utilities serving 92\% of U.S. electricity customers \cite{BrelsfordSD24}. It is released openly and updated every year.

These properties have made EAGLE-I the basis of a rapidly growing body of work. 
It has been used to assess resilience at the state level \cite{AbdelmalakRW22, AbdelmalakIACCESS23, BhusalPMAPS24}, to relate outages to heat waves, winter storms, hurricanes, thunderstorms and compound weather \cite{RahmanERC25, StanishevskaArxiv25, leeIEEEaccess25, sakiScientificReports25, LeeIACCESS24, leeIRI25}, and to train outage prediction models \cite{cruzBIGDATA23, BaembitovTPEC26, WatsonIEEEAccess24}. 
It has also been used to estimate the social costs and inequities of outages \cite{ShuaiEST25, LiArxiv25, stevensPIE25, bhusalPESGM24}, and to support risk assessment and infrastructure planning \cite{PianskyArxiv25, cantorPESIM26}. 
Derived products, such as the event-correlated USECPO dataset \cite{USECPO_Dataset}, extend its reach further.

However, EAGLE-I records customers out rather than events, so it cannot be used directly for resilience analysis. 
Its raw files change format across years and contain records that violate the data specification. 
Records go missing when the collection process times out, which happens most often during the large events that matter most \cite{BrelsfordSD24}. 
We also find long periods in which a county reports a frozen value, or never reports fewer than a fixed number of customers. 
As Section~\ref{sec:LiteratureReview} shows, existing studies address these problems only partially, briefly, and sometimes inconsistently. 
Most define events with fixed thresholds and group records by time alone, so a single event can merge unrelated outages from across a state. 
None of the reviewed studies detects flatline or stuck periods, and none uses the surrounding outage levels to tell collection gaps from genuine restorations. 
As a result, findings from different studies are difficult to compare or reproduce.

This paper presents a reproducible, end-to-end pipeline that turns raw EAGLE-I data into resilience events and event-level metrics. The main contributions are:
\begin{enumerate}
    \item A systematic account of the problems in EAGLE-I data and their fixes, including format changes across years, invalid and duplicate records, the timing uncertainty caused by 15-minute sampling, and missing data.
    \item A gap ranking metric that uses the outage levels before and after a gap, and its duration, to separate data collection gaps from genuine restorations, so that large events are not fragmented.
    \item The identification of two data artifacts not reported in prior work, flatline periods and stuck periods, together with rolling-window methods to detect them.
    \item Extraction of county events and of multi-county events based on both time and location \cite{AhmadAccess26}, with outage and restore processes and resilience metrics computed for each event. An Iowa example shows that events extracted this way match the footprint of the storm reports, while time-only grouping does not.
    \item A comparison of EAGLE-I events and metrics with detailed utility outage data, EIA reliability indices, and OE-417 major event reports. It shows where EAGLE-I can be relied on and where its limitations matter.
    \item Open-source code that implements these methods, and a processed dataset, WORD \cite{wordDataset}, produced with them.
\end{enumerate}

For clarity, we use the following terminology when referring to the thresholds used in event processing from the EAGLE-I data: \textit{Event-detection threshold} is used to identify events from the EAGLE-I data. Once events are identified, \textit{Large-event threshold} is used to identify large/extreme resilience events from all the events.

The rest of the paper is organized as follows. 
Section~\ref{sec:LiteratureReview} reviews how EAGLE-I has been processed in prior work. 
Section~\ref{sec:eagleiDataDescription} describes the EAGLE-I data, its format and its coverage. 
Section~\ref{sec:DataCleaning} describes the data problems and the methods to correct them, including timing uncertainty, inconsistent records, data gaps, flatline periods and stuck periods. 
Section~\ref{sec:Events} explains how county events and multi-county events are extracted from EAGLE-I data. 
Section~\ref{sec:metrics} lists the event resilience metrics and their uncertainties. 
Sections~\ref{sec:DetailedDataComparison} and \ref{sec:EIAcomparison} compare EAGLE-I with detailed utility outage data and with EIA reports. 
Section~\ref{sec:discussion} discusses the applicability of the methods, and Section~\ref{sec:conclusions} concludes the paper.

\section{Literature Review}\label{sec:LiteratureReview}

Brelsford et al. \cite{BrelsfordSD24} published the data descriptor for the EAGLE-I platform in 2024.
The data descriptor explains the EAGLE-I dataset and documents its known limitations: outages shorter than 15 minutes are not reliably captured, the collection process is subject to timeouts during extreme events, and coverage is incomplete for small, rural, and municipal utilities.
Brelsford et al. also introduced a quantitative Data Quality Index (DQI) for 2018–2022 EAGLE-I data to characterize temporal changes in coverage rates and data-collection errors across Federal Emergency Management Agency (FEMA) regions. 

The EAGLE-I data is notably more granular than the primary competing public source of large-event outage data in the United States, the Department of Energy's DOE-417 \cite{doe417} mandatory reporting system. 
DOE-417 data cover only events affecting more than 50,000 customers or 300 MW of load, are reported at the county or state level without consistent disaggregation, and provide only event start and end times. EAGLE-I, by contrast, captures outages of all sizes at 15-minute intervals and at the county level. 
The USECPO dataset \cite{USECPO_Dataset} attempts to bridge this gap by combining EAGLE-I data with DOE-417 reports to produce an event-correlated outage dataset. This synthesis is valuable for benchmarking but ultimately inherits the constraints of both sources: the customer-level granularity and temporal precision of EAGLE-I, and the threshold-driven, mandate-based coverage of DOE-417. Events identified in one dataset often do not match those in the other in terms of magnitude or timing, and the event-correlation process requires subjective design choices about geographic and temporal matching windows.

The most common approach to event extraction from EAGLE-I data is to define an outage event as a period during which the number of customers without power in a county exceeds some threshold. 
Two early studies by Abdelmalak et al. \cite{AbdelmalakRW22, AbdelmalakIACCESS23} established the dominant form of this paradigm. 
Their resilience assessment framework identifies events using two thresholds based on a fixed percentage of a county's total customer population: a lower event-detection threshold (5\%) that defines the start and end of an event, and a higher large-event threshold (25\%) that classifies events as significant. The framework then extracts resilience metrics (impact rate, recovery rate, duration, and total customers interrupted) and fits probability distributions to those metrics for each state in the continental U.S.

Bhusal et al. \cite{BhusalPMAPS24} run a direct sensitivity analysis on both types of thresholds from Abdelmalak et al. \cite{AbdelmalakRW22, AbdelmalakIACCESS23}. They vary the thresholds and show event counts and durations change substantially across that range. 
They also proposed a modification. In large counties such as Harris County, TX, a 25\% large-event threshold can exceed 50,000 customers, so events that DOE-417 would classify as major may fall below it. They therefore capped the large-event threshold at min(25\%, 50,000) and set the event-detection threshold at 20\% of the large-event threshold.

Koob et al. \cite{koobSIGSPATIAL25} use the EAGLE-I data and define an outage event based on an event-detection threshold of 10\% of a county's historic maximum outage magnitude for two consecutive time intervals (duration $\geq$ 15 minutes). 
They identify 1,061 qualifying events across 22 selected counties over a 9-year span (2014-2022). Notably, they flag that their peak-magnitude and AUC features are influenced by raw customer counts rather than population, leading to county-level clustering artifacts.

Percentage-based thresholds defined in terms of a county's total customers have clear advantages. They are simple, transparent and easy to reproduce. 
They also express impact as the share of a community affected, which is meaningful for resilience. 
On the other hand, the same percentage corresponds to very different numbers of customers. 
With a 5\% threshold, an event starts when 100 customers lose power in a county with 2,000 customers, but only when 10,000 lose power in a county with 200,000 customers. 
Event counts and characteristics can therefore differ between counties exposed to similar weather, which should be considered when comparing counties of different sizes. 
In addition, EAGLE-I does not cover all customers in every state and year, so the choice of denominator affects which events are detected.

An alternative approach is used by Shuai et al. \cite{ShuaiEST25} where they used a county-specific percentile threshold. The threshold is set at the 99th percentile of customers without power per 15-minute interval during their 2023 study period.
This approach adapts to each county's own outage history, so counties of different sizes are treated on comparable terms. As with any data-driven threshold, its value depends on the calibration period and on the quality of the data in it. 
Artifacts such as flatline and stuck periods (Sections \ref{sec:Dataflatlines} and \ref{sec:DataStuckPeriods}) can shift the estimated percentile, which the cleaning methods in this paper help address. 
A threshold calibrated on a single year also does not reflect seasonal changes in baseline outage levels.

Rahman et al. \cite{RahmanERC25} similarly employ a county-specific percentile threshold, set at the 85th percentile of all historical customer outage observations in each county, and additionally merge events separated by less than one hour while excluding events shorter than one hour. 
All event metrics are assigned to the first day of each event for subsequent analysis. 
Like \cite{ShuaiEST25}, this criterion adapts to each county's history. Its estimates are less precise for counties with few recorded outages.

Another alternative is an event-specific threshold approach. Li et al. \cite{LiArxiv25} define affected areas by comparing the median outage percentage within each ZIP Code Tabulation Area (ZCTA) during a defined storm impact window against a pre-storm baseline. 
For Hurricanes Beryl, Helene, and Milton, the baseline is the week preceding each storm; for Hurricane Ida, where pre-event data are unavailable, the baseline is drawn from a post-restoration window with a more conservative 80\% threshold. 
This event-relative approach is well suited to measuring the incremental impact of named storms with known timing. 
Applying it to systematic event extraction across years and regions would require defining the impact window and baseline without prior knowledge of the storm.

Stanishevska \cite{StanishevskaArxiv25} performs hourly aggregation by selecting the 15-minute timestamp with the highest customer outage count for each hour for each county in a state, and then applies the DOE-417 threshold of 50,000 customers at the state level to identify events. 
Data gaps of up to four consecutive hours are filled by linear interpolation, and larger gaps are discarded. 
Hourly aggregation reduces high-frequency noise, at the cost of sub-hourly detail that can matter for rapid-onset events such as thunderstorms. 
The state-level DOE-417 threshold aligns the events with federal reporting of major disturbances. It is therefore suited to large regional events rather than to county-scale analysis.

Cruz and Munasinghe \cite{cruzBIGDATA23} aggregate EAGLE-I to daily resolution and build next-day-outage prediction models using NCA-LDAS (The National Climate Assessment - Land Data Assimilation System) weather data restricted to the Southeast. 
Their daily aggregation is a coarser version of Stanishevska's \cite{StanishevskaArxiv25} hourly aggregation.
Daily resolution suits next-day prediction but smooths out the dynamics within each day.

Some studies deliberately focus on the non-extreme regime, which has a different objective from resilience-event extraction but shares the same underlying threshold machinery. 
Singh and Omitaomu \cite{singhSIGSPATIAL23} define events with a low threshold ($>15$ minutes duration, or if fewer than 20 customers are interrupted) and explicitly filter out events where more than 50,000 customers are affected for at least one hour, to study ``background" reliability. 
The data artifacts discussed in Section \ref{sec:DataCleaning} are especially relevant in this regime, where small customer counts dominate.

These approaches reflect different views of what makes an outage significant: its size relative to the county, relative to the county's own history, relative to a specific storm, or in absolute terms such as the DOE-417 criterion.
Comparing them systematically and selecting thresholds suited to resilience analysis is the subject of ongoing work.

Yet another approach to extract events from EAGLE-I data is to define them based on weather data. 
Several studies extract EAGLE-I events by associating outage records with independently identified weather events. Lee et al. \cite{leeIEEEaccess25} identify winter storm events from the NOAA storms database and assign all EAGLE-I outages within a window of -3 to +7 days of the midpoint date of each reported storm to that event. 
The fixed temporal window does not adapt to storm duration or severity, may group outages from geographically unrelated concurrent events, and may fail to capture multi-day or sequential storms that progressively weaken infrastructure before triggering outages. The method also requires access to a separate storm database, which may have its own coverage gaps in certain regions or event types.

Piansky et al. \cite{PianskyArxiv25} use EAGLE-I to extract the proportion of customers experiencing outages in each county at particular times of day, combined with the NOAA storms database, to evaluate the potential benefit of undergrounding transmission lines for specific weather hazards. This approach treats EAGLE-I as a source of snapshot proportions rather than as a time series from which events are systematically extracted, and it does not provide a general event-extraction framework.

Saki et al. \cite{sakiScientificReports25} focus on heat waves over the period 2015 to 2022, conducting an analysis at the level of EIA balancing authorities, using county-level event definitions. 
Events are initiated when the number of customers without power first exceeds the 75th percentile of that county's historical outage distribution, and terminate when: (i) a gap of more than one hour appears between consecutive observations, (ii) the customer count falls below the 75th percentile, or (iii) customer impacts decrease by 50\% or more in a single 15-minute timestep. 
The multi-criterion termination rule addresses the difficulty of identifying the end of weather-driven events. 
However, unless data cleaning (as explained in \ref{sec:DataGaps}) is performed, the fixed one-hour gap criterion for termination does not distinguish genuine restoration from data-collection failures. As documented in \cite{BrelsfordSD24}, EAGLE-I collection timeouts occur most frequently during periods of high outage activity, which are precisely the conditions under which the one-hour gap criterion is most likely to be triggered by a collection artifact rather than an actual restoration.

Baembitov et al. \cite{BaembitovTPEC26} combine the Automated Surface Observing Systems (ASOS) data with the dataset developed in \cite{USECPO_Dataset} (which is created using the EAGLE-I data) to predict a weather-dependent ``availability factor" by training a random forest classifier on binned severity.

Lee et al. \cite{LeeIACCESS24} develop an automated framework that maps severe weather events to power outages using EAGLE-I and NOAA storm data, computing resilience metrics including time over threshold, area under curve, and time after the end of the event at the county and state levels. 
The event definition relies on matching EAGLE-I outage windows with NOAA storm records, which introduces the geographic and temporal alignment limitations described in Section~\ref{sec:eventsWithTimeAndLocationMethod}. 
The county-to-utility aggregation required to validate against EIA-reported SAIDI and SAIFI is also imprecise, since the share of customers in each county served by each utility is not known from EAGLE-I alone, limiting the ability to attribute changes in outage behavior to specific utilities or investments.

Lee et al. \cite{leeIRI25} later extended their work from \cite{LeeIACCESS24} by correlating events against the National Weather Service's Valid Time Event Code (NWS VTEC) weather-alert data using a 3-hour-before to 48-hour-after window, and building a weighted impact score combining Area Under Curve (AUC) and likelihood across weather phenomenon combinations.

Watson et al. \cite{WatsonIEEEAccess24} develop a machine learning framework for forecasting tropical storm impacts on the U.S. power grid, training models to predict outage counts from meteorological variables using EAGLE-I data as ground truth. Events are defined implicitly by elevated outage counts coinciding with storm tracks. Although predictive accuracy is validated against held-out storm events, the event-extraction methodology is subordinate to the forecasting objective and is not systematized into a general-purpose catalog.

The works that are discussed so far rely only on temporal information (start time, end time of outages) to define events.
Time-only event grouping produces unreliable results at the state or multi-state scale. When outage records from different counties are grouped into a single event purely on the basis of temporal continuity, the resulting events can span several counties and involve outages caused by unrelated weather systems in geographically distant regions. This inflates event size and impact statistics and introduces geographic incoherence into any subsequent analysis.

Ahmad and Dobson \cite{AhmadAccess26} address this limitation by proposing an event-extraction framework that uses both time and location. County-level events are first defined using temporal continuity, and then grouped into multi-county events if and only if they overlap in time and occur in neighboring (border-sharing) counties. The method is formulated as a graph problem: county events are represented as nodes, edges connect pairs of nodes whose events overlap in time and whose counties share a border, and multi-county events are identified as the graph's connected components. The improvement in geographic fidelity is consequential: resilience metrics computed from correctly bounded events reflect the experience of the counties actually affected, rather than being diluted by the inclusion of unrelated outages.
Despite this methodological advance, Ahmad and Dobson \cite{AhmadAccess26} do not address the full range of data quality problems in EAGLE-I data. The present paper builds on this foundation by providing a complete data processing pipeline.

A consistent limitation across the studies reviewed is the inadequate treatment of EAGLE-I data quality problems prior to event extraction. Some of these problems are documented in \cite{BrelsfordSD24} but are frequently unaddressed in downstream work.
The EAGLE-I data quality problems involve anomalous records, timestamp inconsistencies, data gaps, flatline periods, and data-stuck periods.
Neither flatline periods nor stuck periods are addressed in any of the reviewed studies, including those that process multi-year, multi-county EAGLE-I data.
These are discussed in detail in this work, and methods are proposed to identify and resolve these problems.
Stevens et al. \cite{stevensPIE25} document that EAGLE-I's zip-code-level product also exists but is restricted to DOE personnel/contractors, and that when they did get access, it required correcting disaggregation artifacts (some zip-codes had 20\%$+$ erroneous zero-override records). 
These errors introduced specifically by county-to-subcounty disaggregation modeling in EAGLE-I's own pipeline are not covered in this work, as the authors do not have access to data beyond the county level.

Once events are defined in the EAGLE-I data, the next step is to define resilience metrics to do any resilience analysis.
Several studies extract resilience metrics from EAGLE-I events. Abdelmalak et al. \cite{AbdelmalakRW22, AbdelmalakIACCESS23} and Lee et al. \cite{LeeIACCESS24} compute SAIDI and SAIFI; Li et al. \cite{LiArxiv25} convert outage duration into household-level monetary losses using census-linked willingness-to-pay estimates for four hurricanes; Shuai et al. \cite{ShuaiEST25} link outage duration to household energy burdens and climate change beliefs through county-level geospatial regression. 
The accuracy of all such metrics depends directly on the quality of the underlying event extraction. Events fragmented by undetected data gaps yield underestimated customer-hours and restoration times. Events inflated by the spurious merging of unrelated county outages yield overestimated spatial impact and can introduce geographically correlated errors that confound regression and correlation analyses.

Systematic validation of EAGLE-I-derived events against independent data sources remains limited in the literature. Lee et al. \cite{LeeIACCESS24} compare EAGLE-I-derived SAIDI and SAIFI against EIA-reported values for Illinois utilities, finding neither consistent overestimation nor consistent underestimation and observing that large investor-owned utilities track EAGLE-I more closely than smaller cooperatives. This validation tests aggregate annual reliability indices at the utility level rather than the event-by-event accuracy of extracted county-level events. She et al. \cite{USECPO_Dataset} compare EAGLE-I events with DOE-417 reports across geographic locations and time windows, finding systematic disagreement in event magnitudes and timing. EAGLE-I frequently fails to capture DOE-417-reported major events, and when both sources record an event, the customer counts and durations often diverge substantially. 
Cantor et al. \cite{cantorPESIM26} use EAGLE-I as one of three data sources (with NOAA's Storm Events Database and FEMA's National Risk Index) to estimate customer-outage and duration measures per threat type for a regional risk index, and separately note that 32–35\% of DOE-417 physical/ICS attack entries have missing data. This shows that DOE-417 is incomplete.
Taylor et al. \cite{TaylorEnergyReports23} cross-validate machine learning-based prediction results (17 states, 15,872 events) from web-scraped data against utility data with high correlation (0.94-0.996). However, they use web-scraped data from Data Fusion Solutions rather than EAGLE-I. This kind of ground-truth comparison is missing for EAGLE-I event-level validation.

Bhusal et al. \cite{bhusalPESGM24} correlate EAGLE-I outages against the Centers for Disease Control and Prevention and Agency for Toxic Substances and Disease Registry Social Vulnerability Index (CDC/ATSDR SVI) themes and find no strong correlation, explicitly warning that hazard-agnostic vulnerability indices may not be calibrated to energy outcomes.
Bhusal et al. \cite{BhusalPMAPS24} run the same exercise against FEMA's National Risk Index, finding that Risk and Expected annual loss (EAL) correlate with event/impact/recovery duration but not with other metrics, and that there is no strong relationship with the Social Vulnerability or Community Resilience components.
Stevens et al. \cite{stevensPIE25} show that at zip-code resolution, far more SVI variables become statistically significant than at county resolution, arguing that EAGLE-I's county-level aggregation itself may be suppressing detectable equity relationships.

The foregoing review identifies five interconnected gaps that motivate the methods proposed in this paper:
\begin{enumerate}
    \item No systematic and reproducible preprocessing pipeline for EAGLE-I data has been published. Each existing study either omits preprocessing or applies ad hoc corrections, making results difficult to compare and potentially perpetuating the same data errors. 
    \item Existing threshold-based methods use either fixed percentages of county customers \cite{AbdelmalakRW22, AbdelmalakIACCESS23, BhusalPMAPS24} or county-specific percentiles \cite{RahmanERC25, ShuaiEST25}. Each suits different purposes, but they have not been compared systematically, and their interaction with the data artifacts described above has not been examined.
    \item With the exception of \cite{AhmadAccess26}, no method groups outage records by spatial adjacency, thus producing geographically incoherent events that conflate outages from distinct weather systems across different regions. 
    \item No published method distinguishes data collection gaps from genuine outage restorations using outage context, which leads to systematic fragmentation of large events. 
    \item No end-to-end pipeline has been published that takes raw \text{EAGLE-I} data through cleaning, county event extraction, and multi-county event grouping by both time and location, while producing a consistent set of event-level metrics.
\end{enumerate}
The present paper addresses gaps 1, 3, 4 and 5. Gap 2 is ongoing work.

\section{EAGLE-I Data}\label{sec:eagleiDataDescription}
\begin{figure}[ht]
    \centering
    \includegraphics[width=1\linewidth]{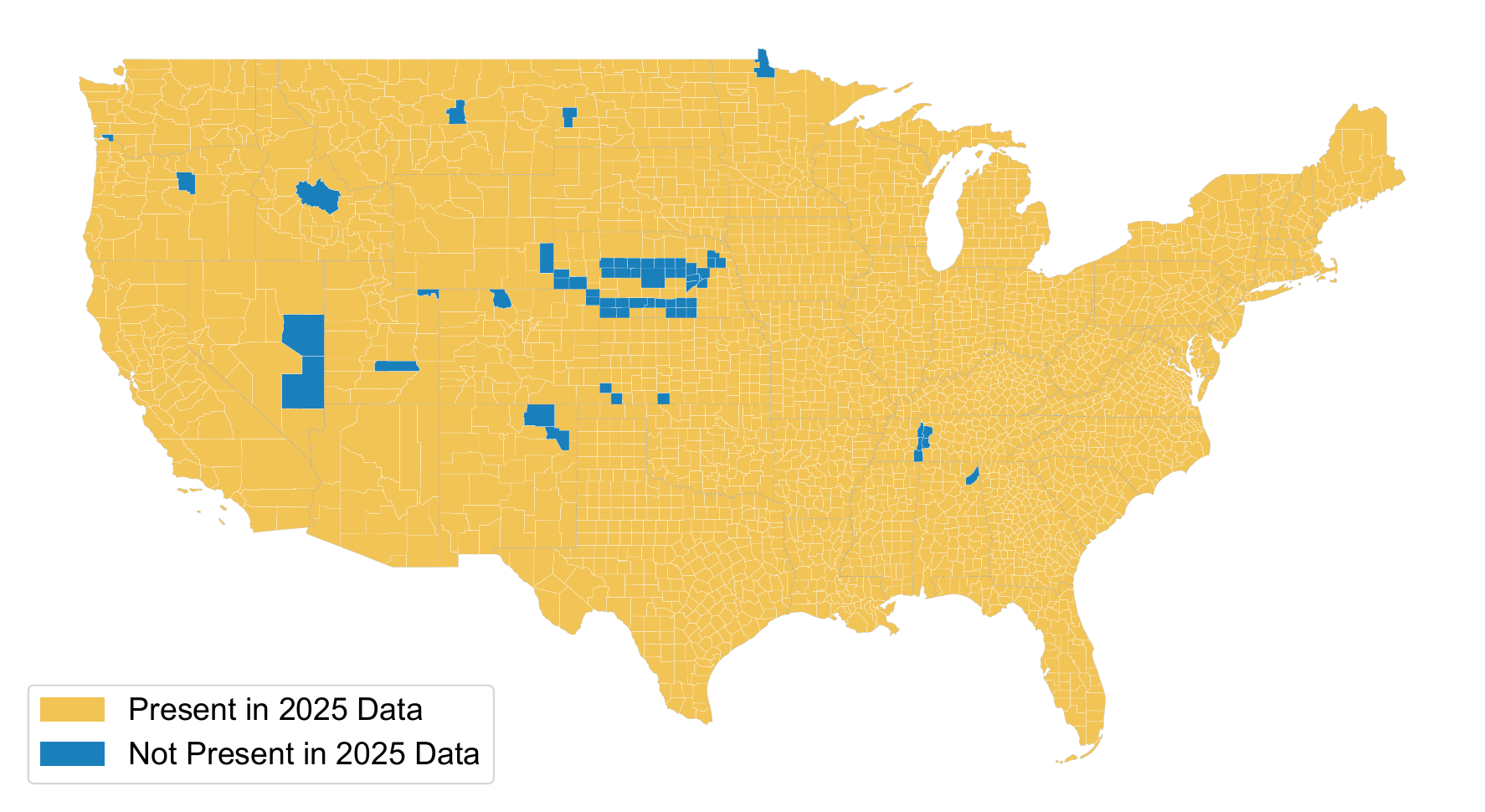}
    \caption{Counties present in the 2025 EAGLE-I data}
    \label{fig:county_coverage_2025}
\end{figure}

\begin{figure}[ht]
    \centering
    \includegraphics[width=1\linewidth]{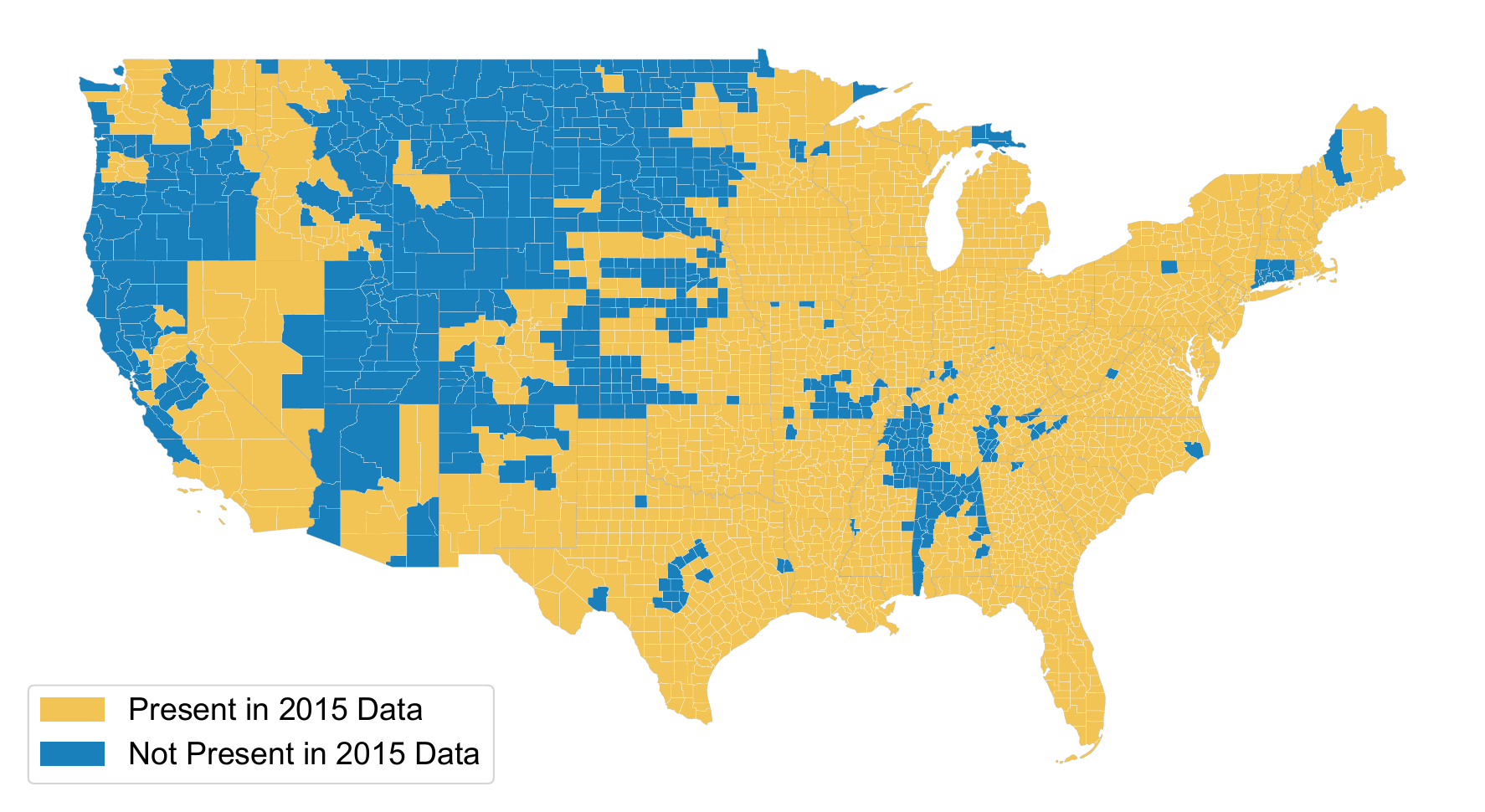}
    \caption{Counties present in the 2015 EAGLE-I data}
    \label{fig:county_coverage_2015}
\end{figure}

EAGLE-I collects power outage data by web scraping utility websites across the US and updates electricity service interruptions every 15 minutes, aggregating them at the county level. 
Starting in 2014, the dataset spans all 50 states, the District of Columbia, and U.S. territories, including Puerto Rico and the Virgin Islands, but excludes Guam, American Samoa, and the Northern Mariana Islands.
As of 2026, the latest EAGLE-I data is available for the year 2025, which covers 3,046 out of 3,109 counties and county equivalents in the continental U.S. (see Fig. \ref{fig:county_coverage_2025}). The counties included in the 2015 EAGLE-I data are shown in Fig. \ref{fig:county_coverage_2015} to show how much the data coverage has improved over this period.

\begin{figure}[ht]
    \centering
    \includegraphics[width=1\linewidth]{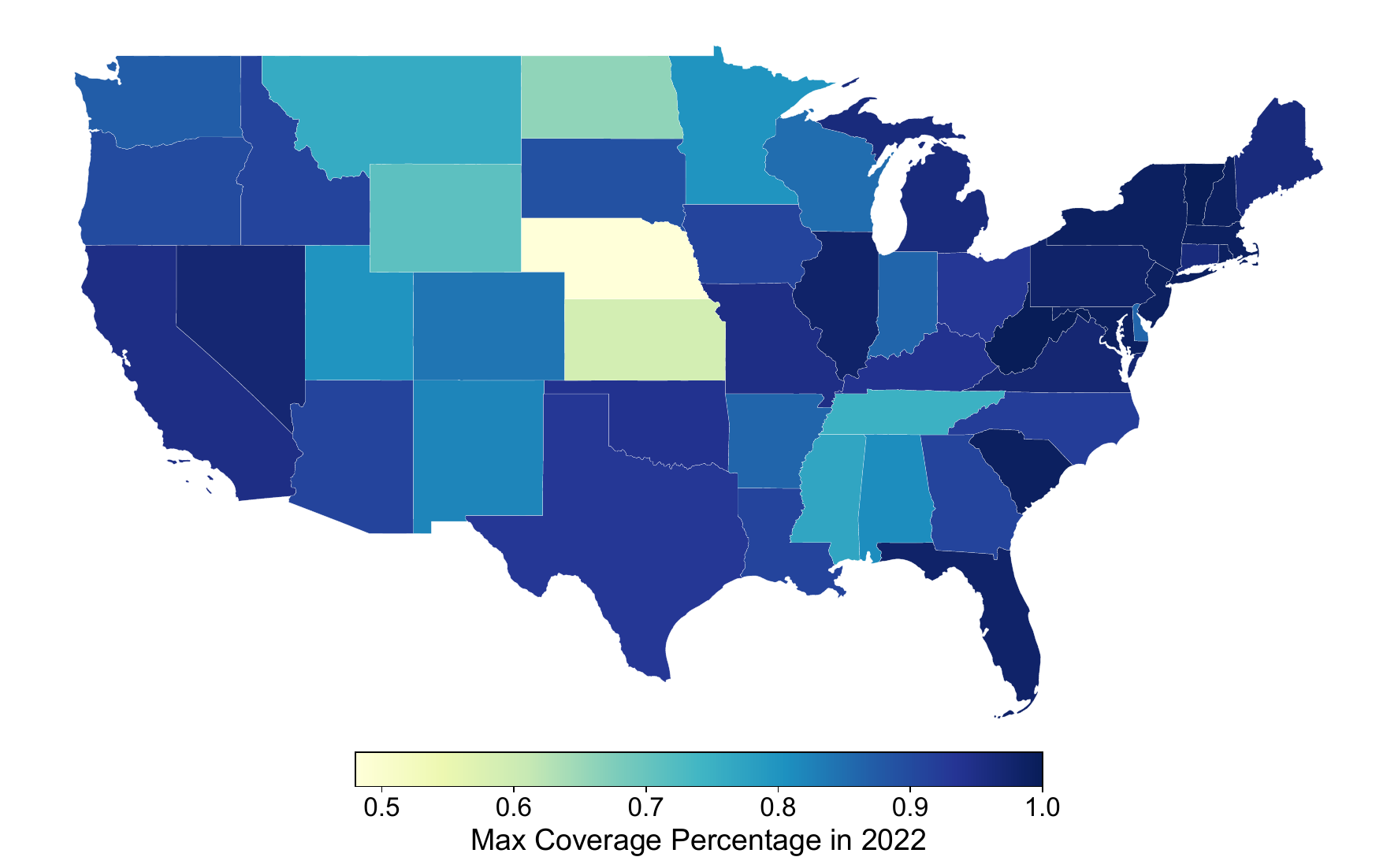}
    \caption{EAGLE-I State Level Coverage in 2022}
    \label{fig:state_coverage_2022}
\end{figure}

It should be noted that although a county's outage data is present in the EAGLE-I dataset, data from all utilities within that county may not be available in EAGLE-I. This is explained in \cite{BrelsfordSD24}, and a separate supplemental file `coverage\_history.csv' is provided with the EAGLE-I data to show the total number of customers in each state each year from 2018 to 2022 and how many are covered in the EAGLE-I data. 
The maximum percentage of customers covered in each state during 2022 in the EAGLE-I data is shown in Fig.~\ref{fig:state_coverage_2022}.  
Additionally, a Data Quality Index for the 10 FEMA regions is also provided in another supplemental file `DQI.csv' with the EAGLE-I data. It is the weighted sum of four metrics that characterize the coverage and efficiency of the data collection process \cite{BrelsfordSD24}.

By 2022, EAGLE-I included data from 456 electric utilities serving 146 million customers, representing 92\% of the U.S. electric utility customer base. 
The remaining 8\% are served by utilities that do not provide near-real-time outage data accessible to EAGLE-I, primarily small, rural, and municipal entities with limited IT infrastructure.
EAGLE-I's customer outage data collection process monitors public electric utility customer outage websites every 15 minutes.
Each collection run starts at the :00, :15, :30, and :45 mark of each hour.
After parsing the raw data, a geographic normalization procedure is applied to aggregate it and create county-level records \cite{BrelsfordSD24}.

\subsection{Data Format}
\begin{figure}[ht]
    \centering
    \includegraphics[width=1.0\linewidth]{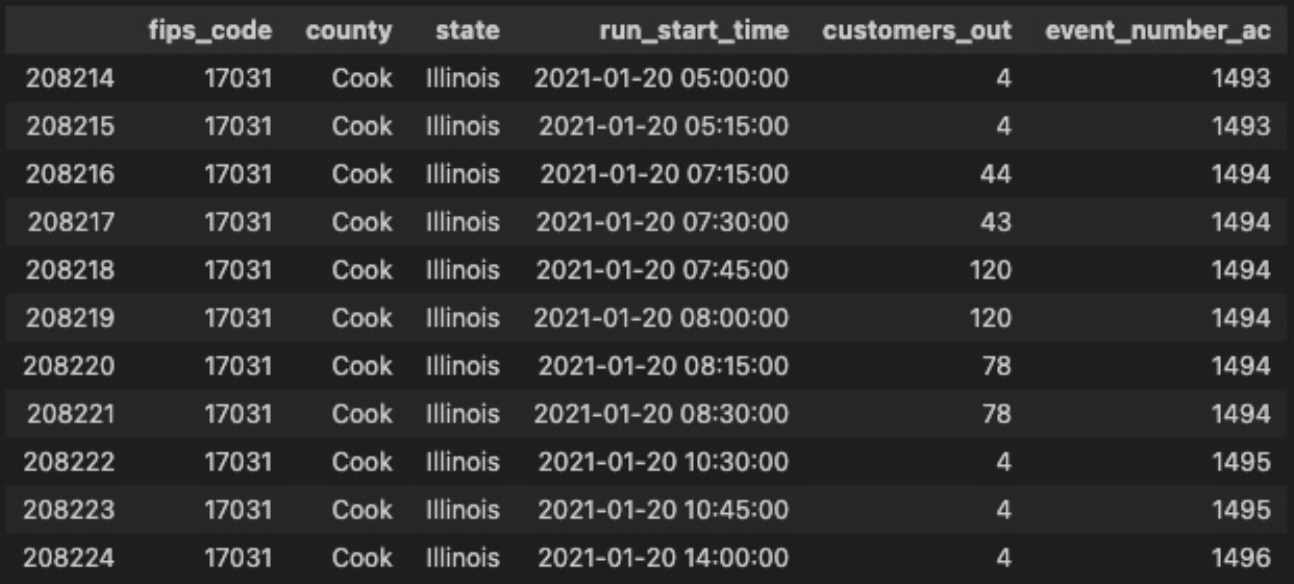}
    \caption{Snippet of EAGLE-I data}
    \label{fig:eventDataExample}
\end{figure}

The outage data in the EAGLE-I dataset is divided into separate files for each year. Each file has the following information:
\begin{itemize}
    \item Run start time: Date and timestamp provided in UTC in the format ``MM/DD/YY 00:00". This timestamp marks the beginning of the time when the EAGLE-I starts webscraping data from utilities websites.
    \item Customers Out: The total number of customers without power for that county at each timestamp (UTC).
    \item County, FIPS code, State: The county in which the power outage occurred, along with its FIPS code and state name.
\end{itemize}
Figure \ref{fig:eventDataExample} shows a data snippet of the EAGLE-I data.

\section{Data Cleaning}\label{sec:DataCleaning}
The EAGLE-I data collection process faces different challenges, some of which are discussed in \cite{BrelsfordSD24}. As a consequence, different errors and ambiguities appear in the data. 
In the following sections, we discuss these discrepancies and provide guidance on how to correct them.

\subsection{Uncertainties in outage start and end times}\label{sec:uncertainties}
The EAGLE-I data collection run starts every 15 minutes and takes less than 5 minutes to parse the outage websites of all utilities \cite{BrelsfordSD24}.
The 15-minute return period means that outages lasting less than 15 minutes are captured only if they occur at the moment the web parsers extract data from the utility’s website. 
If $\Delta t$ is the duration of an outage (in minutes) such that $\Delta t < 15$, then it has a $\Delta t / 15$ chance of being detected by the web parser (assuming that the utility website reflects outages instantly).
Consequently, 10-minute outages have a 2/3 chance of being represented, while 5-minute outages have a 1/3 chance of being detected by the web parser.

\begin{figure}[ht]
    \centering
    \includegraphics[width=1.0\linewidth]{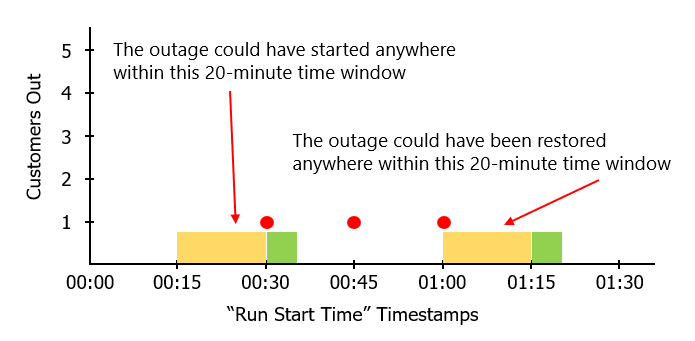}
    \caption{Uncertainties in the outage start and end times in the EAGLE-I data.}
    \label{fig:uncertainties}
\end{figure}

The 15-minute time difference between consecutive data collection runs and the 5-minute run duration are shown as golden and green blocks, respectively, in Fig. \ref{fig:uncertainties}. 
Three entries of a single customer experiencing a power interruption in a county, at 00:30, 00:45, and 01:00, are shown in Fig. \ref{fig:uncertainties}. 
Although a single interrupted customer appears at 00:30 in the data, it doesn't mean that an outage with one interrupted customer started at 00:30. It could have started anytime between 0:15 and 00:35.
Similarly, we see no interrupted customer entry at 01:15, indicating that the previous outage has been restored. However, that outage could have been restored at any time between 01:00 and 01:20. 
Due to this discrepancies in data collection and parsing time, the real customers interruption time may vary with uncertainty of 10 minutes to 20 minutes gap.
However, if we assume that once the collection run is started, the outage data of a certain county is parsed after one minute, and this one-minute time gap stays the same for that county every time the collection run starts, then we are left with an uncertainty of 15 minutes in the outage start time and outage end time.
One way to model these uncertainties is to assume a uniform distribution of outage start times within a 15-minute window preceding the time at which the outage is recorded in the data. Similarly, the restore time following the last recorded outage can be assumed to follow a uniform distribution within a 15-minute window.
However, it is entirely possible that the outage was restored within the 15-minute window, and another outage began during that same window. Since we have no visibility for the 15-minute time gaps, we don't know how many outages occurred during those time intervals. 
For the sake of simplicity, we can assume that it is the same outage and disregard any other outages that may have occurred during the 15-minute time window.
Nonetheless, this data limitation affects results such as outage duration, the number of outages, and the total number of customers interrupted within a given time range.

\subsection{Data Inconsistencies}
According to the data specifications, timestamps for which the total number of interrupted customers in a county is zero are not recorded in the EAGLE-I outage data.
However, upon checking, such records exist in the data files where customers interrupted are reported as zero. This data inconsistency can be resolved simply by removing those records.
Additionally, records with valid timestamps but missing customers-interrupted values also exist in the data, which are also processed by removing them.
Both of these inconsistencies account for 5.4\% of the data from 2014 to 2025.

The EAGLE-I data is sampled at 15-minute intervals; thus, each timestamp should have `:00', `:15', `:30', or `: 45' as the minutes value and `:00' as the seconds value. 
However, some data records (less than 1\%) have other values. This is resolved by rounding the inconsistent timestamps to the nearest 15 min slot not already occupied in the data (maximum customers-interrupted value is selected if conflict occurs with existing 15 min slots).
There are also duplicate timestamp entries in some counties, notably in Michigan and California, which are resolved by taking the maximum customers-interrupted value at each timestamp, as a conservative approximation.

There is an inconsistency in the naming of columns across years.
The columns in the files from 2014 to 2020 and 2023 are: fips\_code, county, state, sum, run\_start\_time.
However, the columns in the files for 2021, 2022, 2024, and 2025 are: fips\_code, county, state, customers\_out, run\_start\_time (the sum is replaced with customers\_out).
Additionally, an extra column, ``total\_customers," is added to the 2024 file, which contains the total number of customers in that county.
One needs to be aware of these naming differences in the automatic batch processing of the EAGLE-I files\footnote{Another point to note in automatic processing of EAGLE-I files is that Connecticut replaced its eight counties with nine new county-equivalent planning regions in 2025. Therefore, the EAGLE-I data till 2024 has eight counties and the 2025 data has nine county-equivalents, with no direct mapping between the two.}. 

\subsection{Data Gaps} \label{sec:DataGaps}
Sometimes, when a utility has a high number of outages, or its website has a high amount of traffic, such as during an extreme weather event, the outage data collection process hits the maximum time allowed waiting for the utility data to load and will move on to the next utility to avoid hanging up the ETL (Extract, Transform, and Load) process on one website.
Outages not recorded due to such timeout errors are typically captured in the next 15-minute interval when the parser comes back to that website, as explained in \cite{BrelsfordSD24}.
However, this results in data gaps where there were customers interrupted in a county but are not captured in the data.
Without correction, these gaps fragment continuous outage events into multiple shorter events. This problem is most severe precisely when it matters most, i.e., during large weather-driven events. Studies that merge events separated by less than one hour, such as \cite{RahmanERC25}, partially address this issue, but the fixed one-hour window does not adapt to the magnitude of the surrounding outage and does not distinguish data-collection gaps from genuine restorations.

These data gaps can be divided into two types:
\begin{enumerate}
    \item Long periods of missing data: These are easy to detect from a time series plot of the data. These periods often span several months for some counties.
    \item A few missing entries every now and then: These are difficult to detect and are problematic in capturing full events (more on events in section \ref{sec:Events}), as they may break a legitimate large event into multiple small events. A solution to detect and resolve such data gaps is now discussed.
\end{enumerate}

\begin{figure}[ht]
    \centering
    \includegraphics[width=1.0\linewidth]{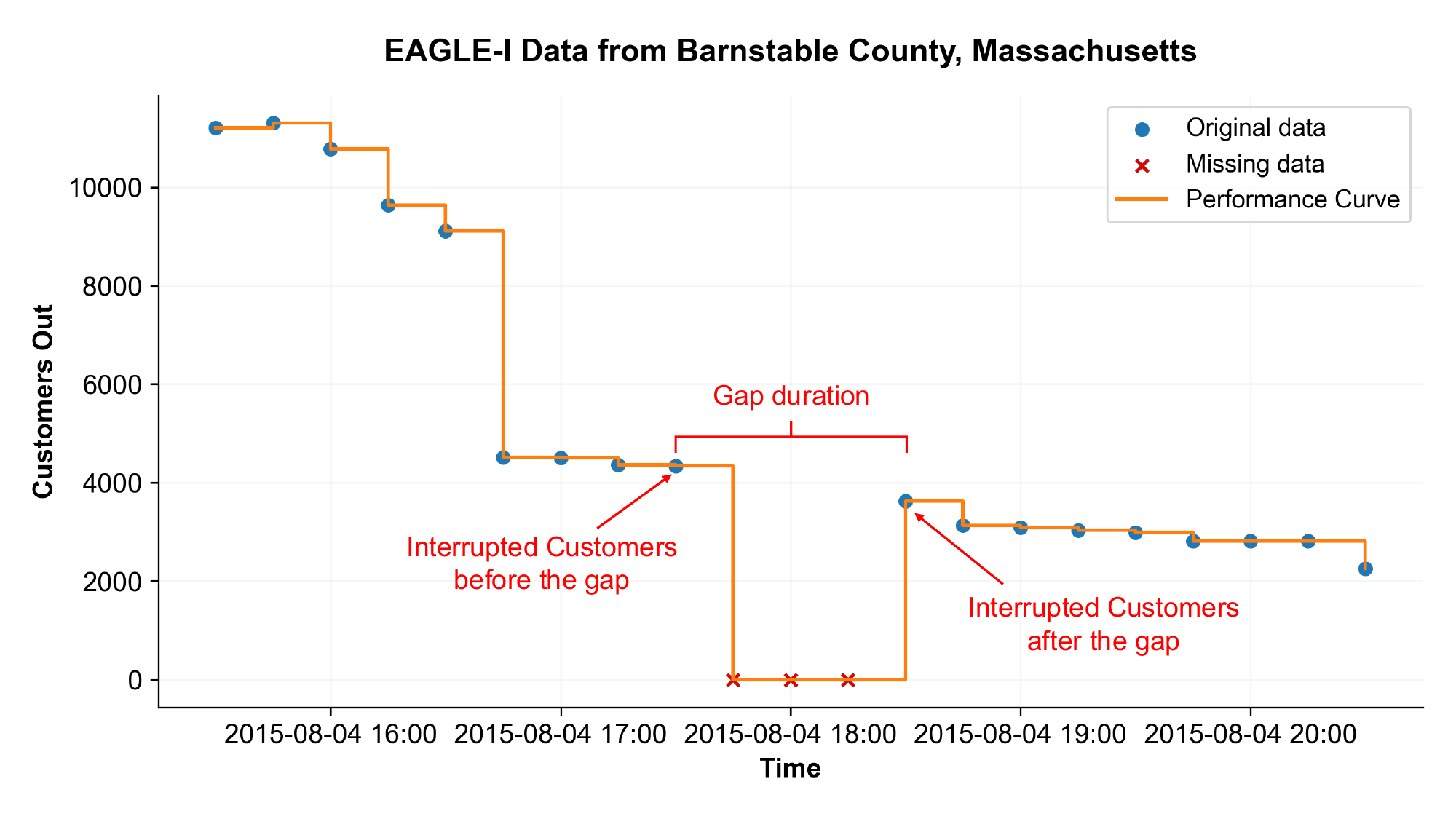}
    \caption{Example of a data gap in the EAGLE-I data.}
    \label{fig:gaps_plot}
\end{figure}

It is important to distinguish between gaps in the data that are actual gaps (where no customers were experiencing outages) and those that are due to the data collection process.
An example of a data gap is shown in Fig.~\ref{fig:gaps_plot}. We note that 4335 customers were experiencing outages at 17:30, and then there is no data for the subsequent three timestamps. However, we then see data showing that 3622 customers experienced outages at 18:30. It is unlikely that all 4335 customers were restored and then 3622 customers were interrupted again after almost an hour. This discrepancy becomes more evident when examining the pattern of interrupted customers during the few hours before and after the gap. 

\begin{figure}[htb]
    \centering
    \includegraphics[width=1.0\linewidth]{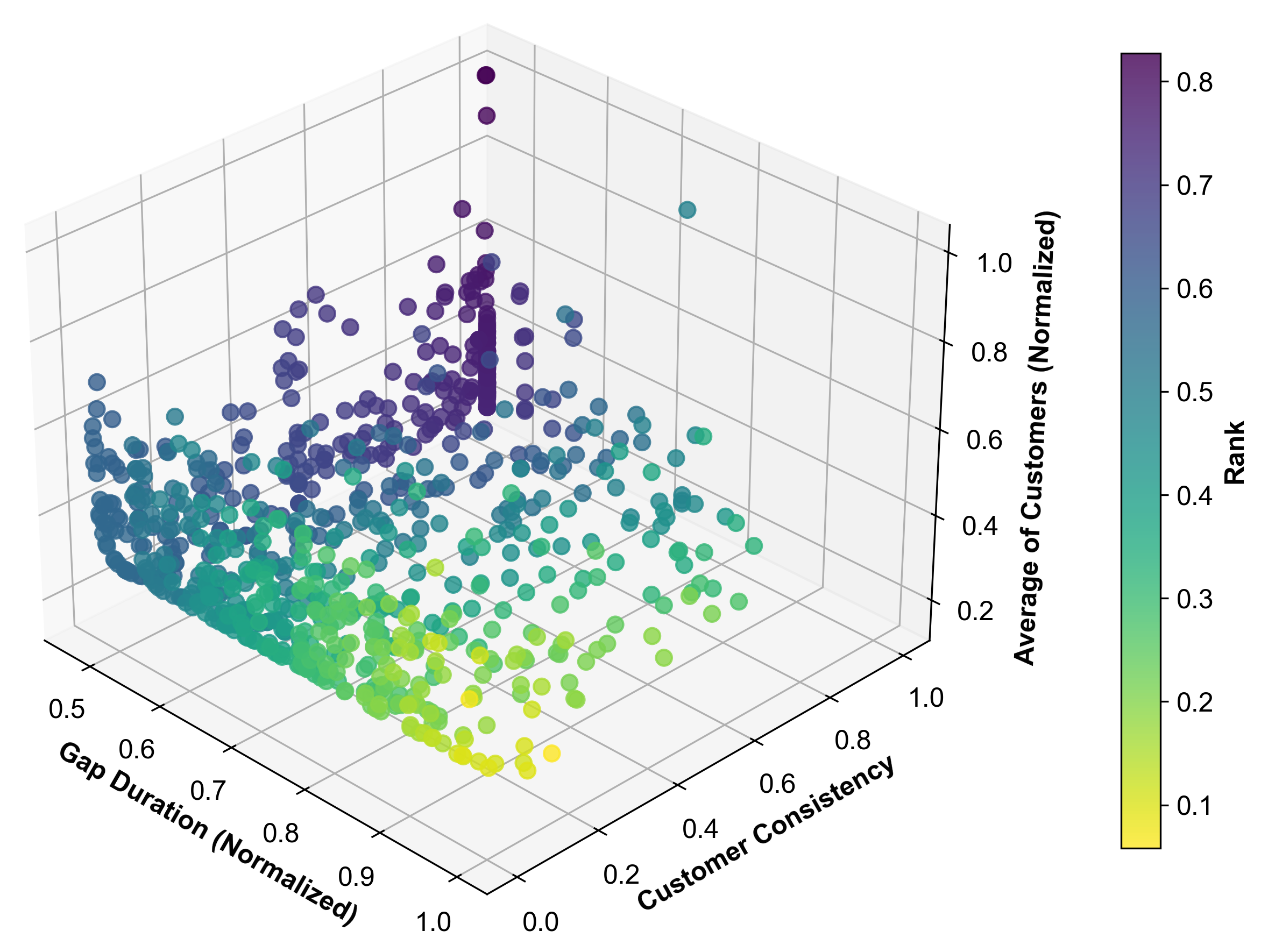}
    \caption{3D scatter plot showing how the three components of the gap rank metric relate to each other and to the metric.}
    \label{fig:rank_metric_3d_plot}
\end{figure}

We propose a rank metric to identify the ``legitimate" data gaps:
\begin{equation} \label{eq:rankMetric}
   0.2\frac{{\rm min}(c_b,c_a)}{{\rm max}(c_b,c_a)} + 0.1\frac{\ln{(1+\bar{c})}}{\ln{(1+\bar{c}_{\rm max})}}+1-\frac{\ln{(1+d)}}{\ln{(1+d_{\rm max})}}
\end{equation}
Here 
$c_b$ is the number of customers interrupted in the last record before the gap, 
$c_a$ is the number of customers interrupted in the first record after the gap, 
$\bar{c}$ is the average of $c_b$ and $c_a$, 
and $d$ is the duration of the gap (in minutes), i.e., the time between bounding records (60 minutes in Fig.~\ref{fig:gaps_plot}). Note that the smallest value of $d$ is 30 minutes, which corresponds to one missed 15-minute gap.
$\bar{c}_{\rm max}$ and $d_{\rm max}$ are the maximum values of $\bar{c}$ and $d$ of all the gaps in a county. 
We filter all gaps in a county's EAGLE-I data that have a duration of no more than 24 hours ($d \leq 1440$) and have at least 20 customers interrupted before the gap ($c_b \geq 20$) and at least 2 customers interrupted after the gap ($c_a \geq 2$).\footnote{The threshold values for $d$, $c_a$, and $c_b$ are heuristics selected after testing data from multiple counties and states. Also, these are reasonably small values so the end results are less sensitive to them.}
We calculate the rank metric \eqref{eq:rankMetric} for all the filtered gaps. 
The ``legitimate" gaps are then identified as those whose rank value is at or above the $q$-quantile of rank values in that county.
A larger $q$ value would select fewer gaps, while a smaller $q$ value would select more gaps. 
We used a quantile that would at least fill all gaps of duration 1 hour or less. 
This is a heuristic, based on testing data from multiple counties and states, and also agrees with the values used in existing works including \cite{RahmanERC25, sakiScientificReports25}.
Given the small percentage of such data gaps relative to the overall data size, the results remain less sensitive to the specific quantile chosen, as long as a reasonable value is used. 
Fig.~\ref{fig:rank_metric_3d_plot} shows how the three characteristics of gaps correspond to a chosen rank metric \eqref{eq:rankMetric} value.
The identified gaps are filled by inserting the missing timestamps in the data with $c_b$ as the customers-interrupted value.
This choice of $c_b$ is made because it adds no fake steps. If, for example, linear fill is used instead then it puts a small change at every missing timestamp. Each one becomes a spurious EAGLE-I outage or restore and distorts the processes. 
Constant fill makes a single change, at the gap end. 
If the number of customers out stays between $c_b$ and $c_a$ during the gap, as when it changes monotonically during the impact or recovery phase of an event, each gap's error in customer hours is at most $|c_b - c_a| \times d/60$. Fluctuations beyond the endpoint values within a gap are not covered by this bound.

\subsection{Data Flatline Periods} \label{sec:Dataflatlines}
\begin{figure}[htb]
    \centering
    \includegraphics[width=1.0\linewidth]{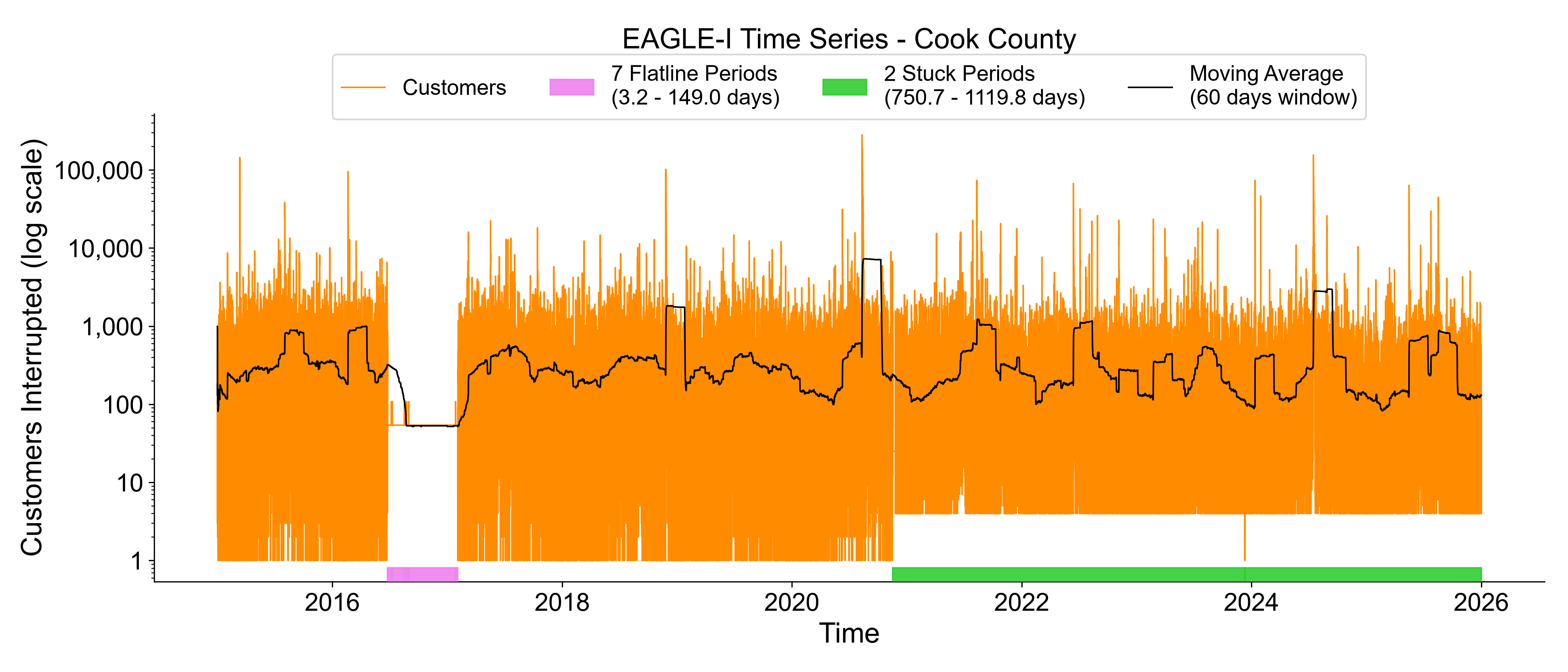}
    \caption{Timeseries of EAGLE-I data from Cook County, Illinois, showing data flatline and data stuck periods (the vertical axis is log scaled).}
    \label{fig:timeline_plot}
\end{figure}

A flatline period is an interval in which a county reports the same nonzero number of customers out for days.
Fig.~\ref{fig:timeline_plot} shows the time series of EAGLE-I data from Cook county, Illinois. 
We notice that the customers-interrupted value remained fixed at 54 from July 2016 to February 2017 in 7 closely occurring periods ranging from 3.2 days to 149 days in duration. 
Such prolonged ``flatline" periods in the data do not track the distribution system and could occur due to various factors affecting the data collection process. 
It is essential to identify such periods in the data and handle them appropriately, as they do not represent the power system's actual behavior. Consequently, their presence in the data can lead to inaccurate results in any analysis. 

We identify such flatline periods by calculating the variance over a moving window.
Let $c_k$ be the $k$-th record of a county, observed at time $t_k$. For each record we compute the sample variance of all records in the trailing window of length $W_f = 12$ hours:
\begin{equation}
    s_k^2 = \operatorname{Var}\{\, c_j : t_k - W_f < t_j \le t_k \,\}
\end{equation}
Record $k$ is flagged when $s_k^2 < 10^{-6}$ and $c_k > 1$. Consecutive flagged records form a run, and runs spanning more than 1 hour are kept. Because the window trails, a run is detected up to $W_f$ after it begins. Its start is therefore moved back to the first record of the unbroken sequence of equal values. A run lasting at least $D_f = 3$ days is classed as a flatline period, with the exception when the customers interrupted value is 1. This is because a repeated single customer out is plausible in small counties and cannot be told apart from a real outage.
Once identified, these flatline periods are excluded from the data.
The removed periods are treated as having no data, and analyses over fixed time windows should exclude them from the observation period.
Interpolating between the endpoints of the flatline period is another alternative, which we do not consider because flatline periods last from days to months, so interpolation would create long artificial events and inflate duration-based metrics and customer hours. 

\subsection{Data Stuck Periods} \label{sec:DataStuckPeriods}
Another anomaly that can be seen in Fig.~\ref{fig:timeline_plot} is the data stuck periods.
A stuck period is an interval in which the reported customers-interrupted values never fall below a floor $m>1$ for prolonged time periods, while values above the floor vary normally. 
Since EAGLE-I data doesn't record values when zero customers are interrupted in a county, the minimum number of customers interrupted in the EAGLE-I data is 1. 
However, the minimum value remains 4 during two periods lasting 750.7 and 1119.8 days from December 2020 to December 2025 (with a short break in December 2023) in Fig.~\ref{fig:timeline_plot}.
Records still disappear when no customers are out, so the floor behaves like left-censoring: true values from 1 to $m$ appear as $m$.
Other than this ``raised floor" effect, the data in that time period are good. 
Therefore, it is imperative to identify these periods in the data and process the results accordingly to avoid introducing bias into the statistics derived from it. 
The floor matters mainly for event detection, so we flag these records as explained below and then select an event-detection threshold that exceed $m$ in a given county.

\begin{figure}[htb]
    \centering
    \includegraphics[width=1.0\linewidth]{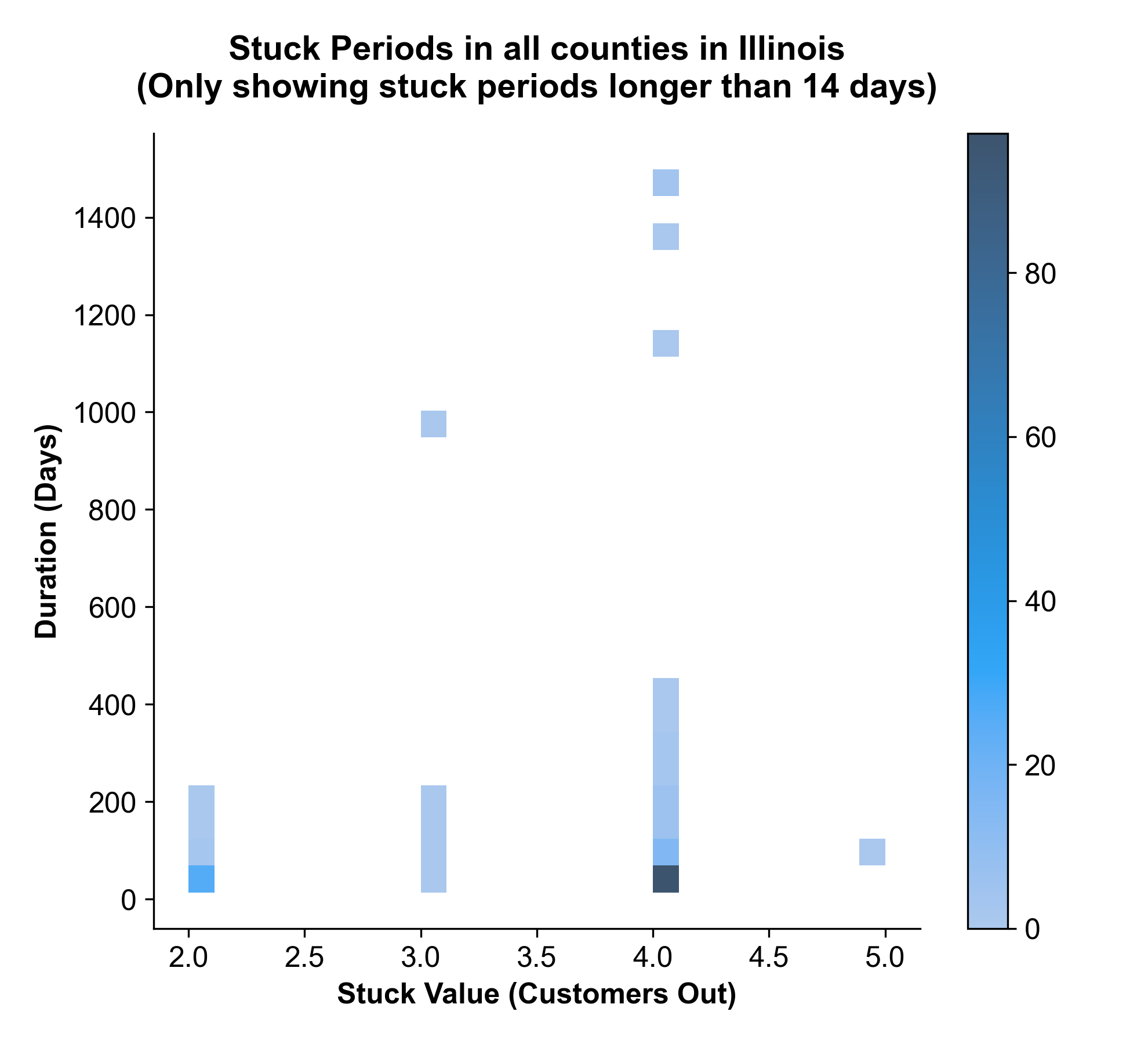}
    \caption{Number of stuck periods versus their duration and customers-interrupted values, in all the Illinois counties.}
    \label{fig:stuck_periods_chart}
\end{figure}

The data stuck periods can be identified by monitoring the minimum value in a rolling window and flagging periods when the minimum remains above 1 for extended durations.
Stuck periods are detected after flatline periods are removed. 
For each record we compute the minimum over the trailing window of length $W_s = 24$ hours:
\begin{equation}
    m_k = \min\{\, c_j : t_k - W_s < t_j \le t_k \,\}
\end{equation}
Consecutive records with $m_k > 1$ form a candidate run, and runs shorter than $D_s = 14$ days are discarded.
For each remaining run, let $m$ be its minimum value, $f$ the fraction of its records equal to $m$, and $v$ the smallest value above $m$. The run is classed as stuck if either condition holds:
\begin{enumerate}
    \item $f \geq 0.001$ and $v - m \geq 2$, meaning the floor is separated from the values above it; or
    \item at least four consecutive records (1 hour) equal $m$.
\end{enumerate}
Stuck periods that overlap a long missing period, with no records for 3 days or more, are split around it. 
Across Illinois, stuck floors range from 2 to 5 customers, and several periods exceed 1,000 days, as shown in Fig.~\ref{fig:stuck_periods_chart}.

\section{Events} \label{sec:Events}
Power system reliability metrics, such as SAIDI, SAIFI, and CAIDI, are calculated using individual outages because reliability is an attribute of outages occurring regularly.
Resilience, on the other hand, is the study of power system behavior under stressed conditions, and it is pertinent to use event-based data (groups of outages) rather than individual outages for resilience analysis and to calculate resilience metrics.
Outages that occur under normal weather conditions can be considered independent of one another (such outages are modeled as Poisson arrivals in reliability evaluation \cite{BillintonBook}). 
However, outages resulting from bad weather are related because they share a common cause, and their restoration depends on one another due to the large number of outages to be repaired and limited number of crews. Therefore, the outages during large events cluster in time. All such outages should be studied together as a single ``event" to properly capture their characteristics and impact on the power system and the customers.

The EAGLE-I data include the number of customers interrupted at particular timestamps in each county. We can use this information to calculate outage events, where each outage event is a set of outages that overlap in time.
It should be noted that for event processing, we disregard the uncertainties in outage times and assume that an outage starts and is restored at the exact timestamps reported in the data.

\subsection{Terminology Used}\label{sec:Terminology}
Before further discussion, we introduce some terminology to avoid confusing related concepts.
\begin{itemize}
    \item \textbf{EAGLE-I records}: individual records in the EAGLE-I data, where each record represents a timestamp and the number of customers interrupted at that timestamp in a particular county.
    \item \textbf{EAGLE-I event}: a group of EAGLE-I records grouped together using an event extraction algorithm.
    \item \textbf{EAGLE-I outages}: number of times the negative performance curve decrements in an event (or positive performance curve increments). These are not the same as actual outages that happened, because we only know the total number of customers interrupted at a certain time, which could have been due to more than one outage starting at the same instant. Moreover, we don't know if any outages happened or were restored during the 15-minute unobserved window.
\end{itemize}

\subsection{EAGLE-I County Events} \label{sec:countyEvents}
To extract events from the EAGLE-I data of a county, we select the county's data, sort it in ascending order of the timestamps, and group all the records with consecutive timestamps together into events using methods explained in \cite[Sec.~5]{AhmadAccess26}.
Fig. \ref{fig:eventDataExample} shows a sample of the EAGLE-I data with individual EAGLE-I records grouped into 4 events. Note that the next 15-minute-spaced timestamp after 2021-01-20 05:15:00 is missing, indicating that all 4 interrupted customers have been restored (recall that EAGLE-I doesn't record the timestamps when no customers are experiencing interruption); hence, event 1493 ends at this point. A new event, event number 1494, starts at 2021-01-20 07:15:00 and continues until 2021-01-20 08:45:00 (the last recorded timestamp is 2021-01-20 08:30:00 and the next 15-minute timestamp of 2021-01-20 08:45:00 is not recorded which means that 78 customers were experiencing an interruption at 2021-01-20 08:30:00 and no customer was experiencing the interruption at 2021-01-20 08:45:00, which is why we consider 2021-01-20 08:45:00 as the event end time). A new event follows, adhering to the same logic.

\begin{figure}[htb]
    \centering
    \includegraphics[width=1.0\linewidth]{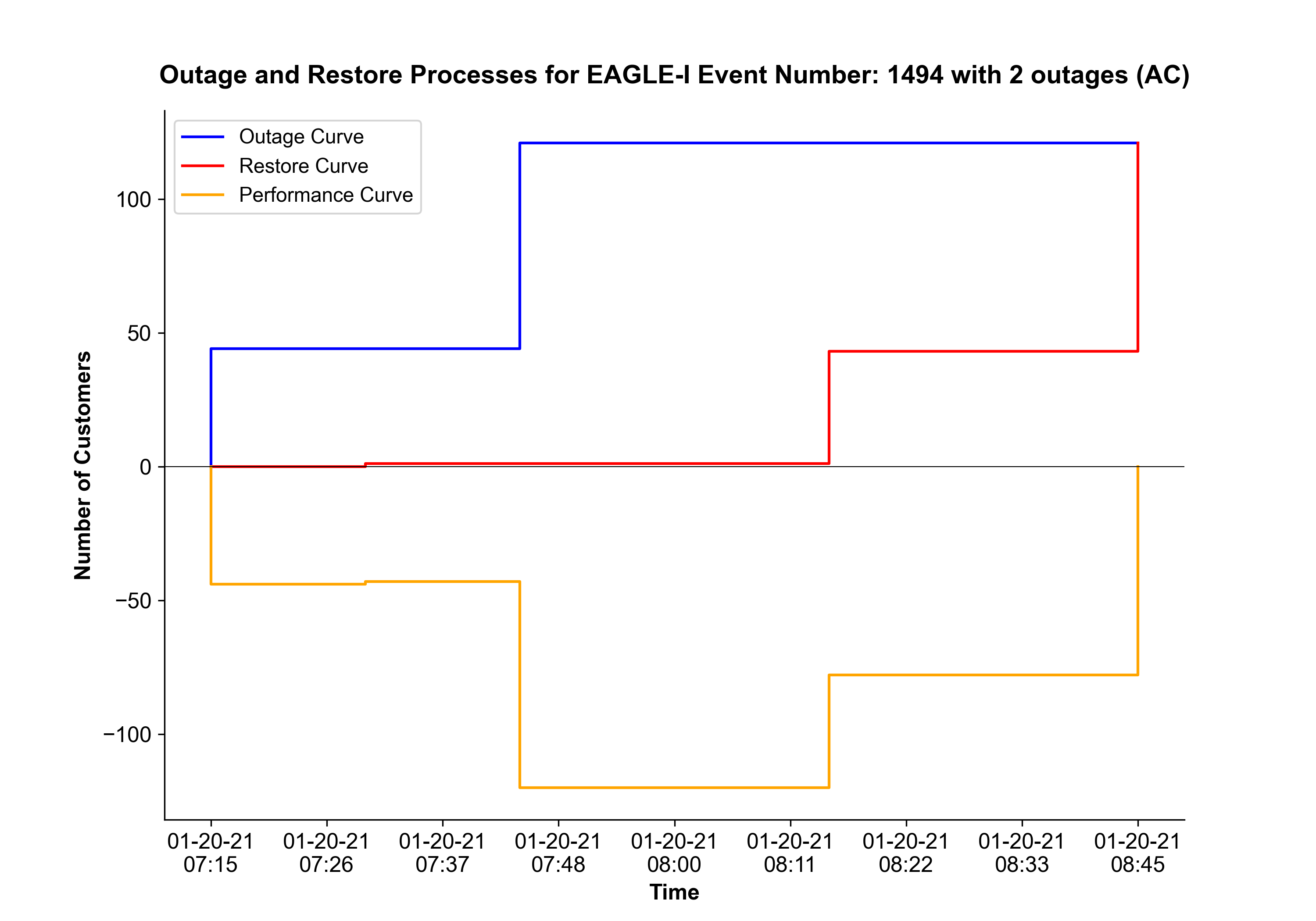}
    \caption{Outage process, restore process, and performance curve of event number 1494 shown in Fig. \ref{fig:eventDataExample}}
    \label{fig:processesExample}
\end{figure}

Once we have defined the events from the data, we extract the EAGLE-I outage and restore processes of each event. The outage process is the cumulative number of customers interrupted in the event, and the restore process is the cumulative number of customers restored in the event \cite{CarringtonPS21}.
We track the number of customers, and whenever it increases,  a new EAGLE-I outage has occurred. Similarly, when the number of customers decreases,  an EAGLE-I restore has occurred.
The outage and restore process of event number 1494, shown in Fig.~\ref{fig:eventDataExample}, is plotted in Fig.~\ref {fig:processesExample}.
If we refer to both Figs. \ref{fig:eventDataExample} and \ref{fig:processesExample}, we see that an outage with 44 customers occurred at 2021-01-20 07:15:00, and another outage with 77 customers occurred at 2021-01-20 07:45:00. 
Whereas, a restore occurred at 2021-01-20 07:30:00, restoring one customer, and another restore occurred at 2021-01-20 08:15:00, restoring 42 customers. The final restore occurred on 2021-01-20 08:45:00, restoring the remaining customers that were interrupted during the event.

\begin{figure}[htb]
    \centering
    \includegraphics[width=1.0\linewidth]{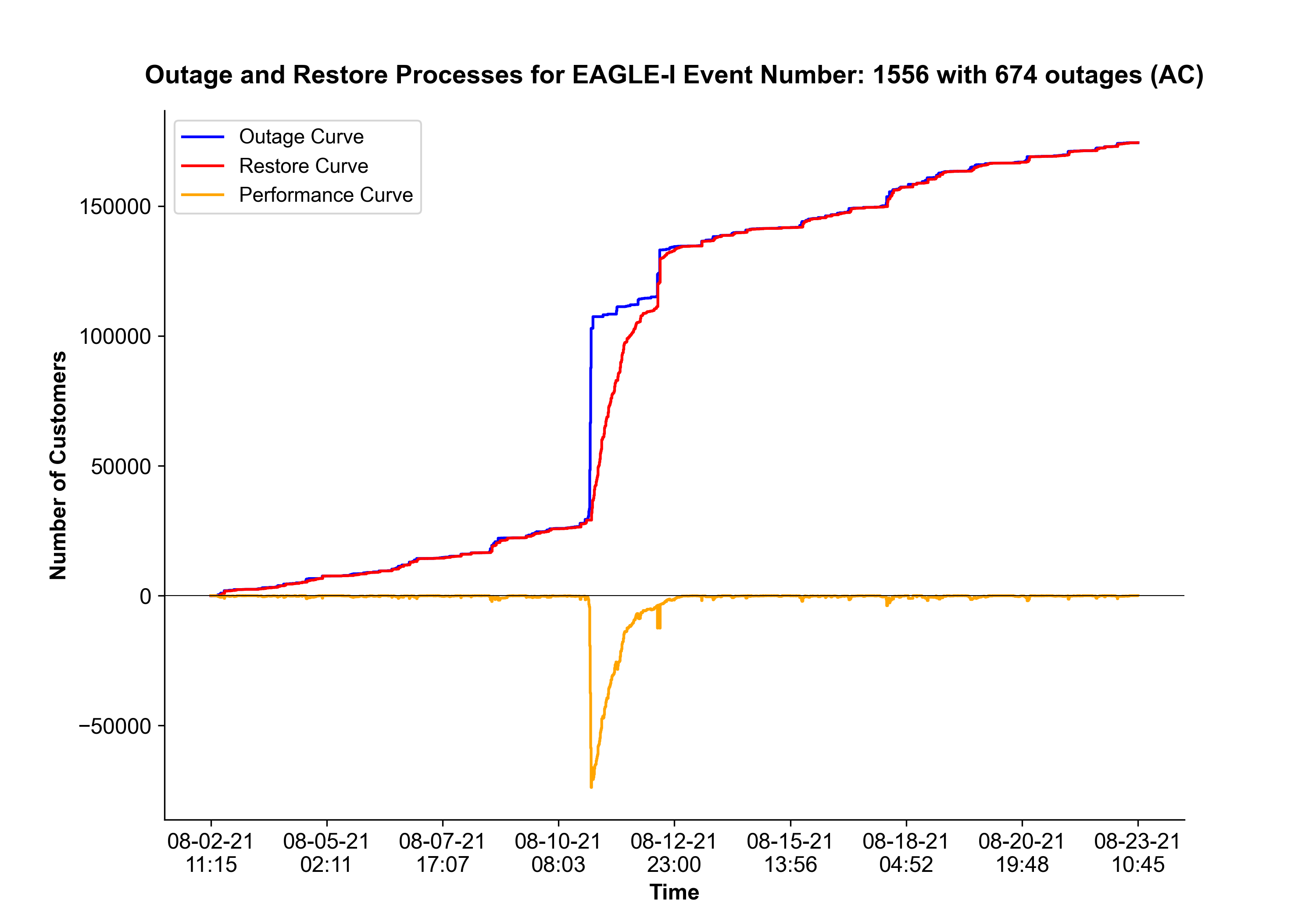}
    \caption{Outage process, restore process, and performance curve of a county event based on the time-only event grouping method.}
    \label{fig:eventWithAC}
\end{figure}

The event extraction method discussed above works well for geographically small, less-populated counties; however, it yields unrealistically long events for others. The reason is that in large and/or densely populated counties, there are almost always a few customers who are interrupted in some part of the distribution system. Since the EAGLE-I data is aggregated at the county level, it will always show some customers as interrupted, causing the event algorithm to continue tracking all outages within the same event. This gives rise to events with ``snake-like" shapes of their processes, where the outage and restore processes closely follow each other, and the performance curve stays very close to zero with almost no body. An example of such an event is shown in Fig.~\ref{fig:eventWithAC}. In this example, we note that a major event occurred at around midnight on August 10, 2021, affecting more than 75,000 customers. Additionally, there were several smaller outages affecting a few customers that should have been treated as separate events, but instead they are all grouped together.

\begin{figure}[htb]
    \centering
    \includegraphics[width=1.0\linewidth]{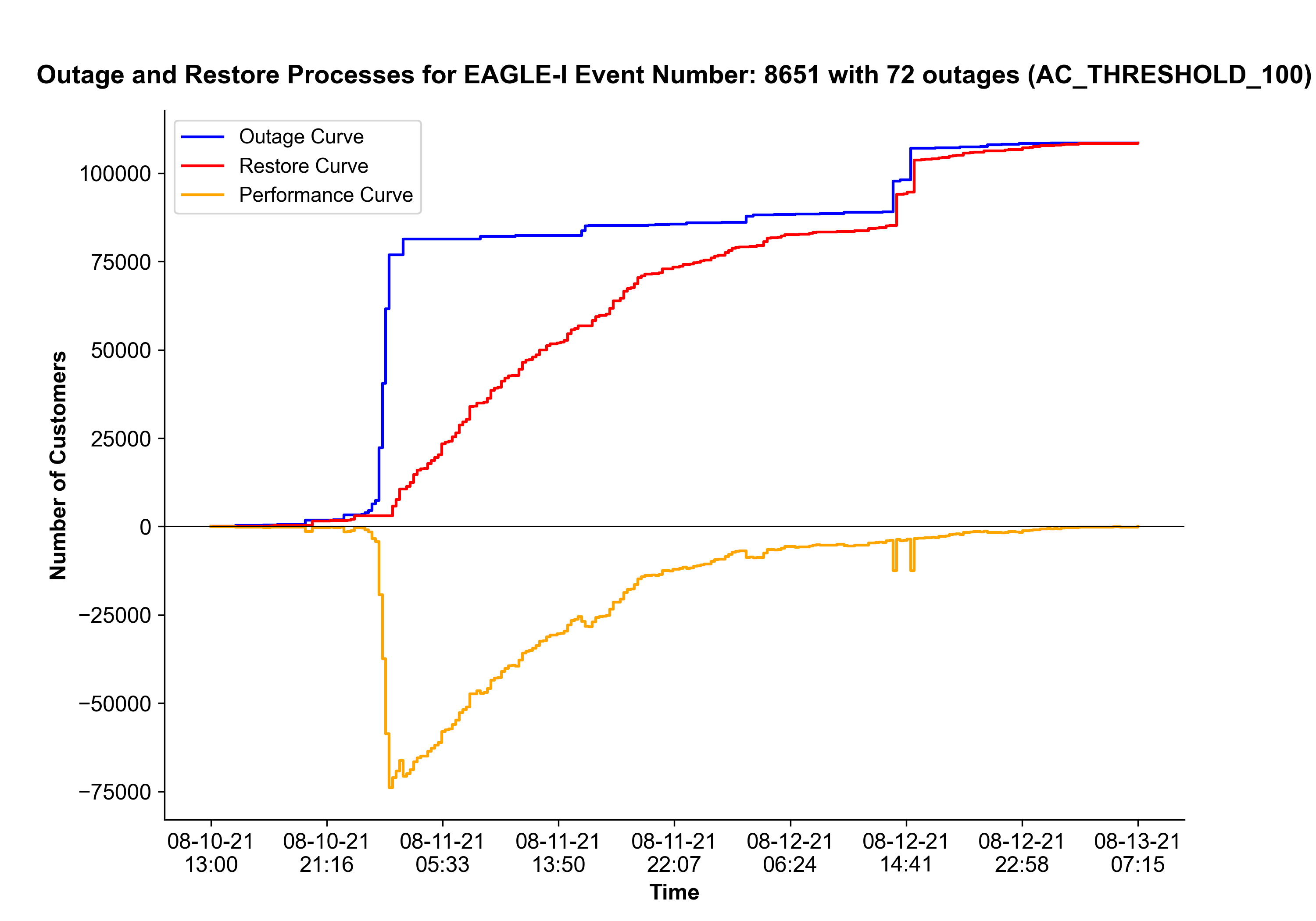}
    \caption{Outage process, restore process, and performance curve of a county event based on the time-only event grouping method with a threshold of 100 customers.}
    \label{fig:eventWithACthreshold}
\end{figure}

One way to address this issue is to implement a threshold for the number of interrupted customers. An event starts when the number of interrupted customers exceeds the threshold and ends when it falls below the threshold. 
If we use a threshold of 100 customers and use this method to find events, then the single event shown in Fig.~\ref{fig:eventWithAC} splits into 80 events, the largest of which is shown in Fig.~\ref{fig:eventWithACthreshold}. 
Threshold selection is ongoing work.

\subsection{Events based on time as well as location}\label{sec:eventsWithTimeAndLocationMethod}
Weather is the predominant cause of large-scale outage events in the power system. The weather is often widespread, spanning multiple counties, if not multiple states. Therefore, to capture the complete impacts of weather events on power systems, it is imperative to define events using data from all the counties involved, not just one. 
EAGLE-I data can be used to identify such events, as it covers nearly all of the US. Although the spatial resolution is limited to counties, it can still be used to extract large-scale power outage events.
One challenge, though, is that when we apply the event extraction method discussed in Section~\ref{sec:countyEvents} to multiple counties simultaneously, we capture a significant number of unrelated outages in faraway counties within each event, thereby unrealistically inflating the event's impact. 
A solution for this is introduced in \cite{AhmadAccess26} and summarized as follows.

\begin{figure}[htb]
    \centering
    \includegraphics[width=1.0\linewidth]{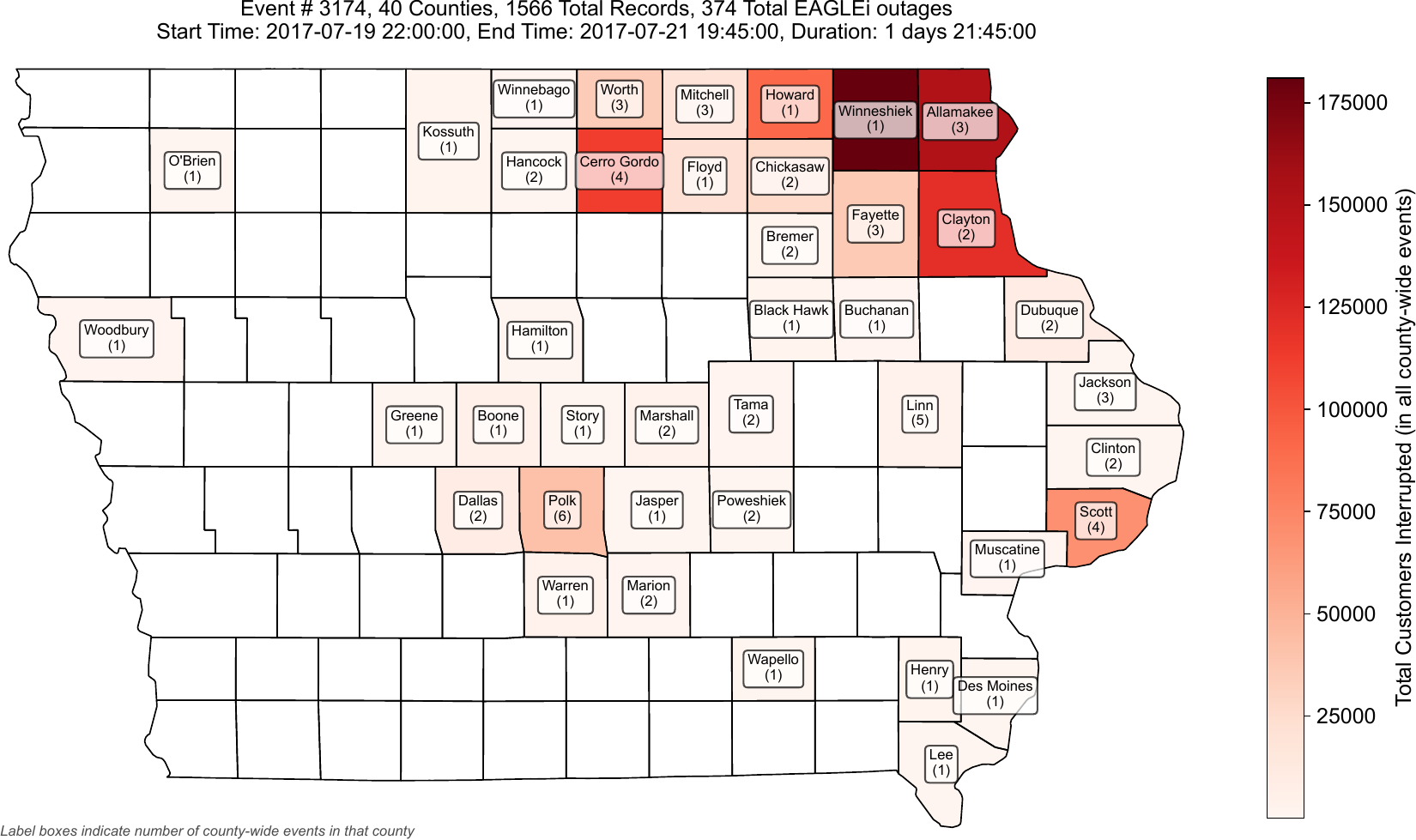}
    \caption{Example of an event in which multiple county-events are grouped using only time.}
    \label{fig:timeOnlyEventExampleMap}
\end{figure}

\begin{figure}[htb]
    \centering
    \includegraphics[width=1.0\linewidth]{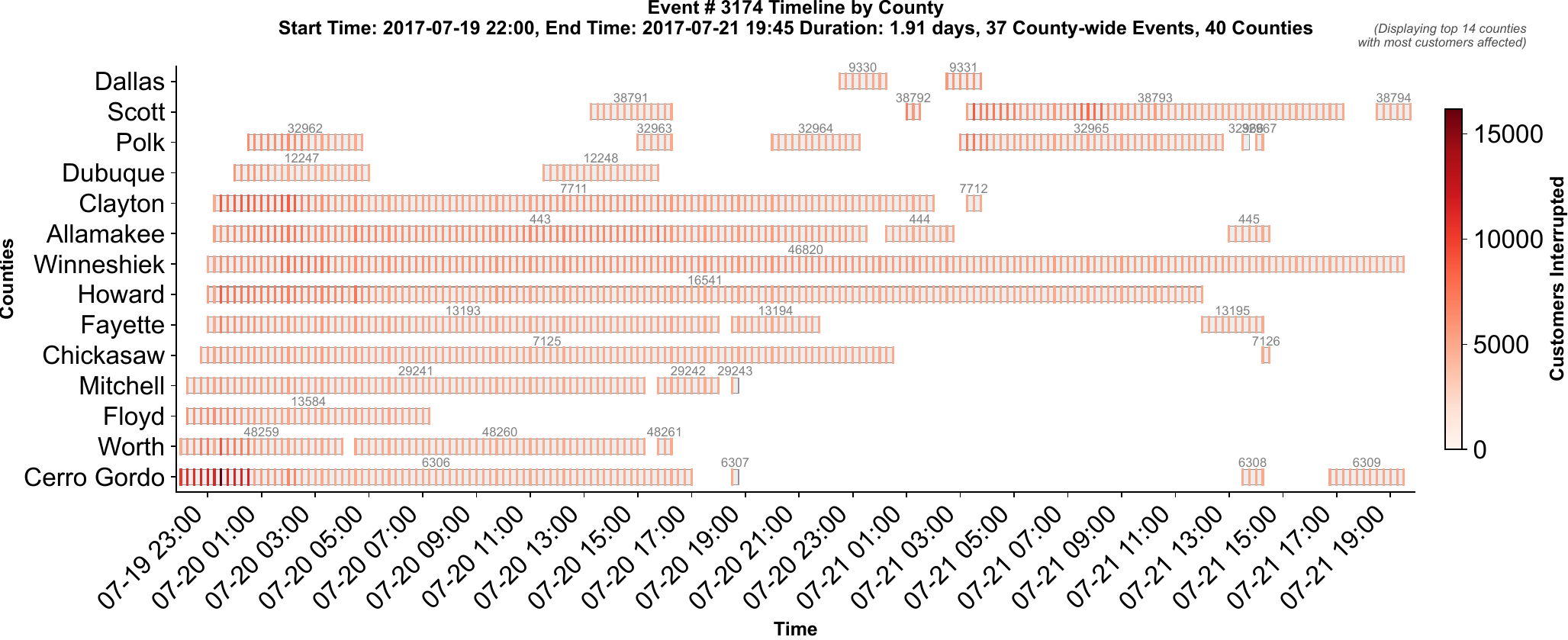}
    \caption{Timeline of the event shown in Fig.~\ref{fig:timeOnlyEventExampleMap}. There are 74 county events across 40 counties in this event, however only 37 events that occurred in 14 counties are shown in this plot.}
    \label{fig:timeOnlyEventExampleTimeline}
\end{figure}

\begin{figure}[htb]
    \centering
    \includegraphics[width=1.0\linewidth]{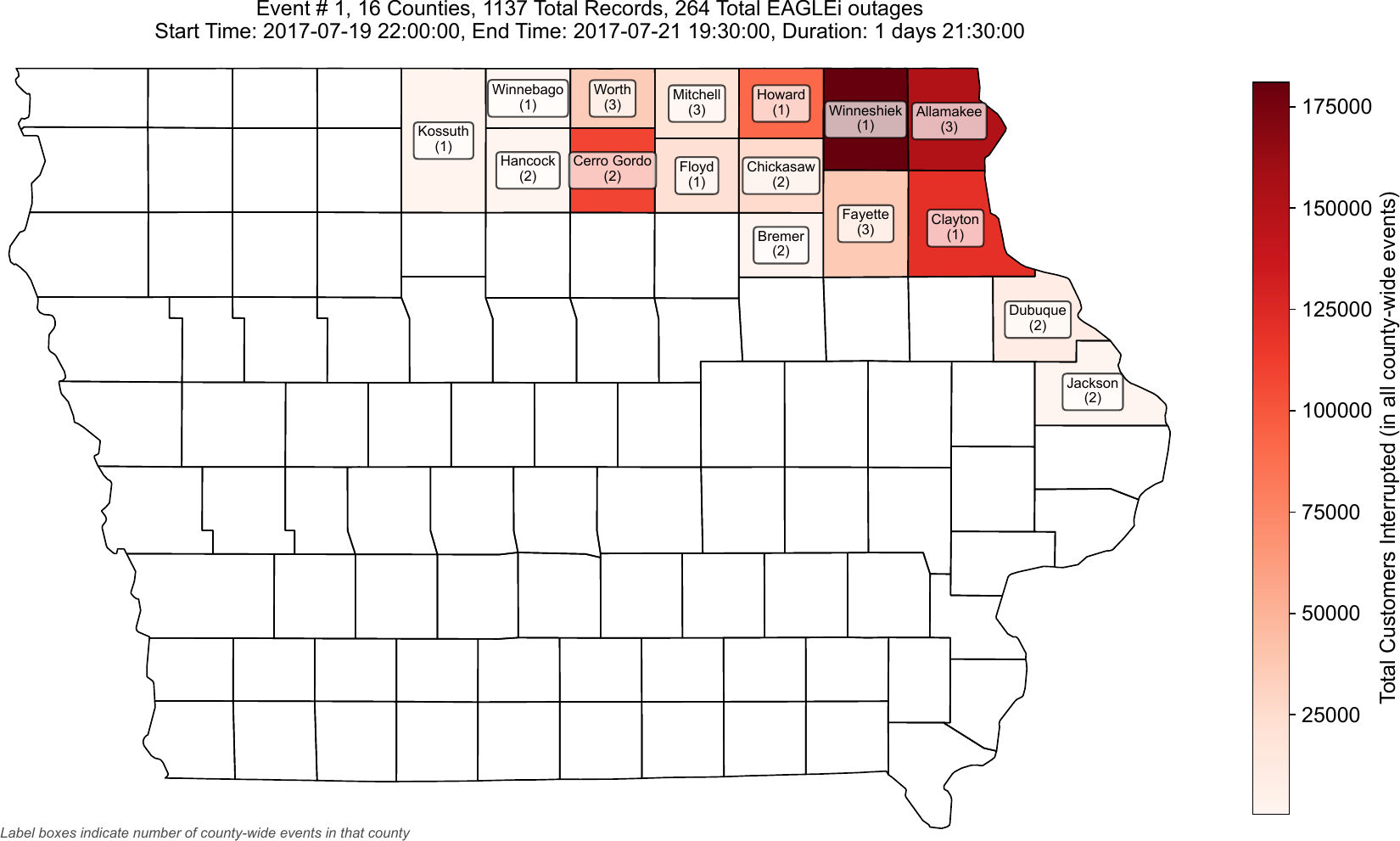}
    \caption{Event formed with the same data as Fig.~\ref{fig:timeOnlyEventExampleMap} but using both time and location information.}
    \label{fig:timeAndLocationEventExample}
\end{figure}

\begin{figure}[htb]
    \centering
    \includegraphics[width=1.0\linewidth]{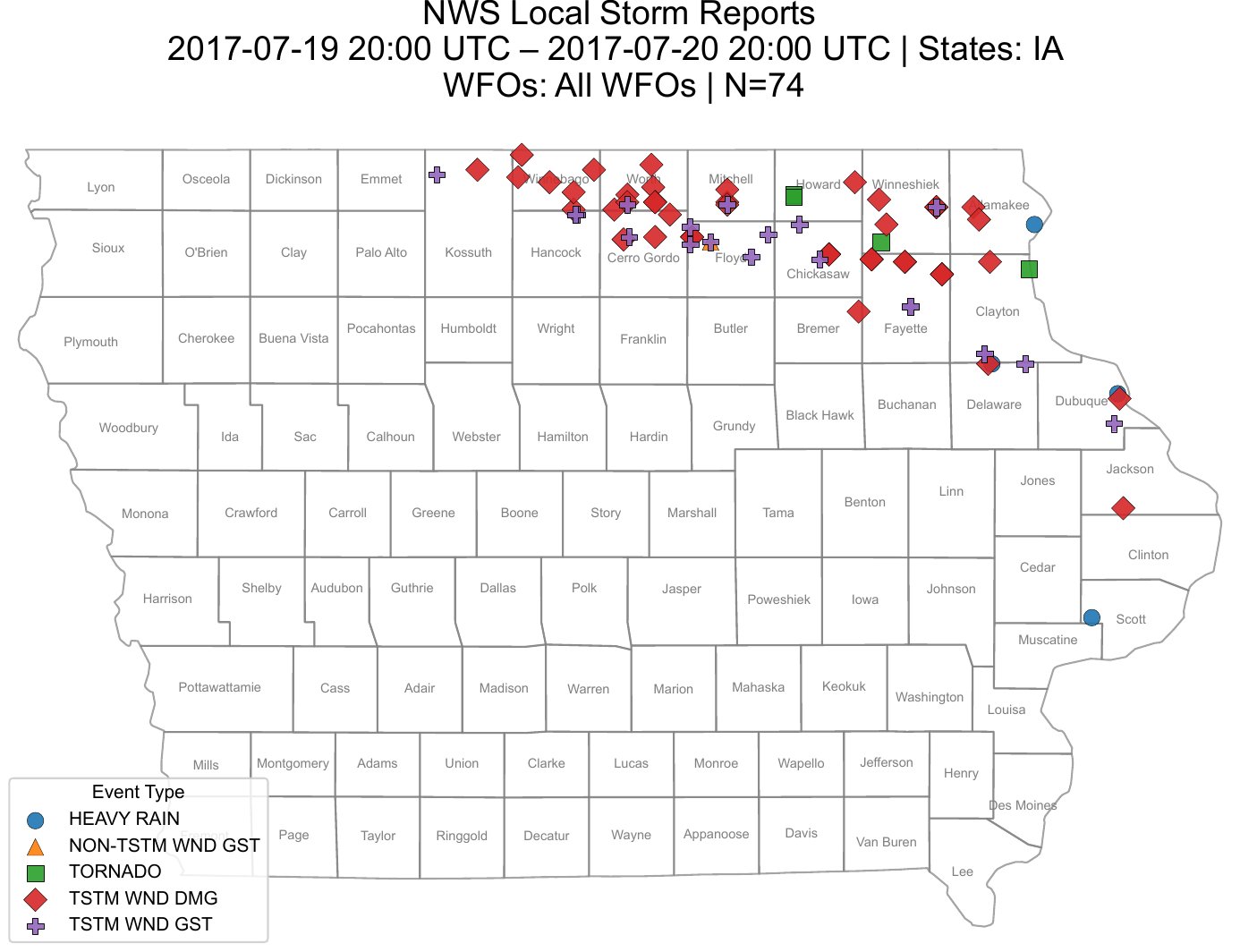}
    \caption{Local storm reports data from IEM \cite{LsrIEM} for the state of Iowa from 07-19-2017 to 07-20-2017.}
    \label{fig:timeAndLocationEventWeather}
\end{figure}

We start by defining the county events as explained in Section~\ref{sec:countyEvents} and then group all the county events together if they: 1) overlap in time and 2) occur in neighboring counties. This results in multi-county events based on time and location. 
For the implementation of this time- and location-based event algorithm, we consider all county events as nodes in an undirected graph and introduce edges between any two nodes if the corresponding county events overlap in time and are in neighboring counties. Once the graph is constructed, events are simply the connected components of that graph. 
The neighboring counties of a county are determined by constructing another graph in which edges exist between two counties only if they share a common border. 
Figs.~\ref{fig:timeOnlyEventExampleMap} and \ref{fig:timeOnlyEventExampleTimeline} show the map and timeline of an event grouped based on time only.
However, if we use an event method based on both time and location, then the same event splits into 34 events, the largest of which is shown in Fig.~\ref{fig:timeAndLocationEventExample}.
The importance and accuracy of the time and location-based event extraction becomes evident when we look at the weather on the same dates when this event occurred, as shown in Fig.~\ref{fig:timeAndLocationEventWeather}. We can clearly see that the severe weather affected only the north-east counties of Iowa, whereas the time-based grouping in Fig.~\ref{fig:timeOnlyEventExampleMap} grouped outages from across the state into the same event. It is only when we use time and location information that we obtain the event shown in Fig.~\ref{fig:timeAndLocationEventExample}, which matches the weather data.

\section{Event Resilience Metrics}\label{sec:metrics}
Once events are defined in the EAGLE-I data, it is straightforward to extract standard metrics from the event's performance curve and its outage and restore processes.
The following are examples of resilience metrics that can be calculated from EAGLE-I events.
\begin{itemize}
    \item Event customer hours
    \item Event customers' nadir
    \item Event duration
    \item Outage process duration
    \item Restore process duration
    \item Time to first restore
    \item SALEDI \cite{ahmadSALEDI26}
\end{itemize}

It should be noted that there will be uncertainties in metrics calculated from the EAGLE-I data due to its inherent limitations discussed in Section~\ref{sec:DataCleaning}.
For example, we can't get the total number of outages in an event due to the 15-minute resolution of the data. 
We can, however, calculate EAGLE-I outages, as explained in Section~\ref{sec:Terminology}, which can be used as a lower-bound estimate for the total number of actual outages that occurred during an event.
Also, the event customer hours calculated from the events in the EAGLE-I data is an estimate of the actual customer hours lost in the event as  calculated from detailed outage data.
These uncertainties are can be negligible for large events however for small events they can be significant. To be more accurate, we could specify a $\pm 15$ minutes margin of error with the event duration metric and $\pm 0.25~\text{hours} ~\times$ peak customers with the customer hours metric.
The comparison of performance curves for different events from the EAGLE-I data and the detailed outage data clearly shows these differences, as explained in Section~\ref{sec:DetailedDataComparison}.

\section{Comparison of EAGLE-I Data with detailed outage data}\label{sec:DetailedDataComparison}
We compare detailed outage data from Barnstable County, Massachusetts with the corresponding EAGLE-I data to evaluate differences between the two.
We choose Barnstable County because it is served almost entirely by a single utility, which makes comparison with EAGLE-I data easier as it is aggregated at a county level.
This comparison enables us to provide examples of events that align well across both datasets, as well as examples that are present in one dataset but either absent or considerably different in the other. Two examples are discussed below.
We use the time-only overlap method for event detection \cite{AhmadAccess26} in the detailed outage data using a 3 hour threshold.

\begin{figure}[htbp]
    \centering
    \subfloat{\includegraphics[width=1.0\linewidth]{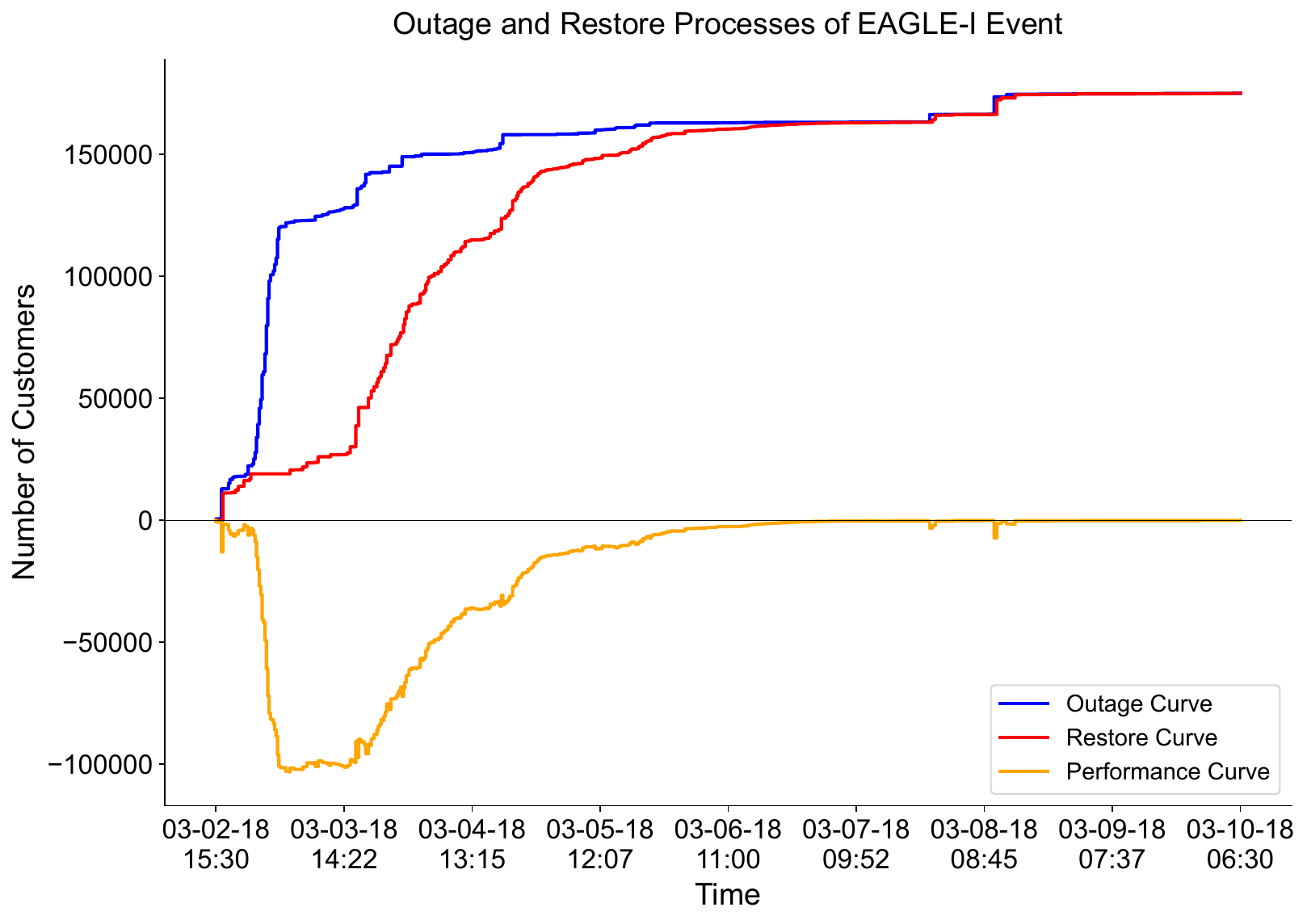}}
    \\
    \subfloat{\includegraphics[width=1.0\linewidth]{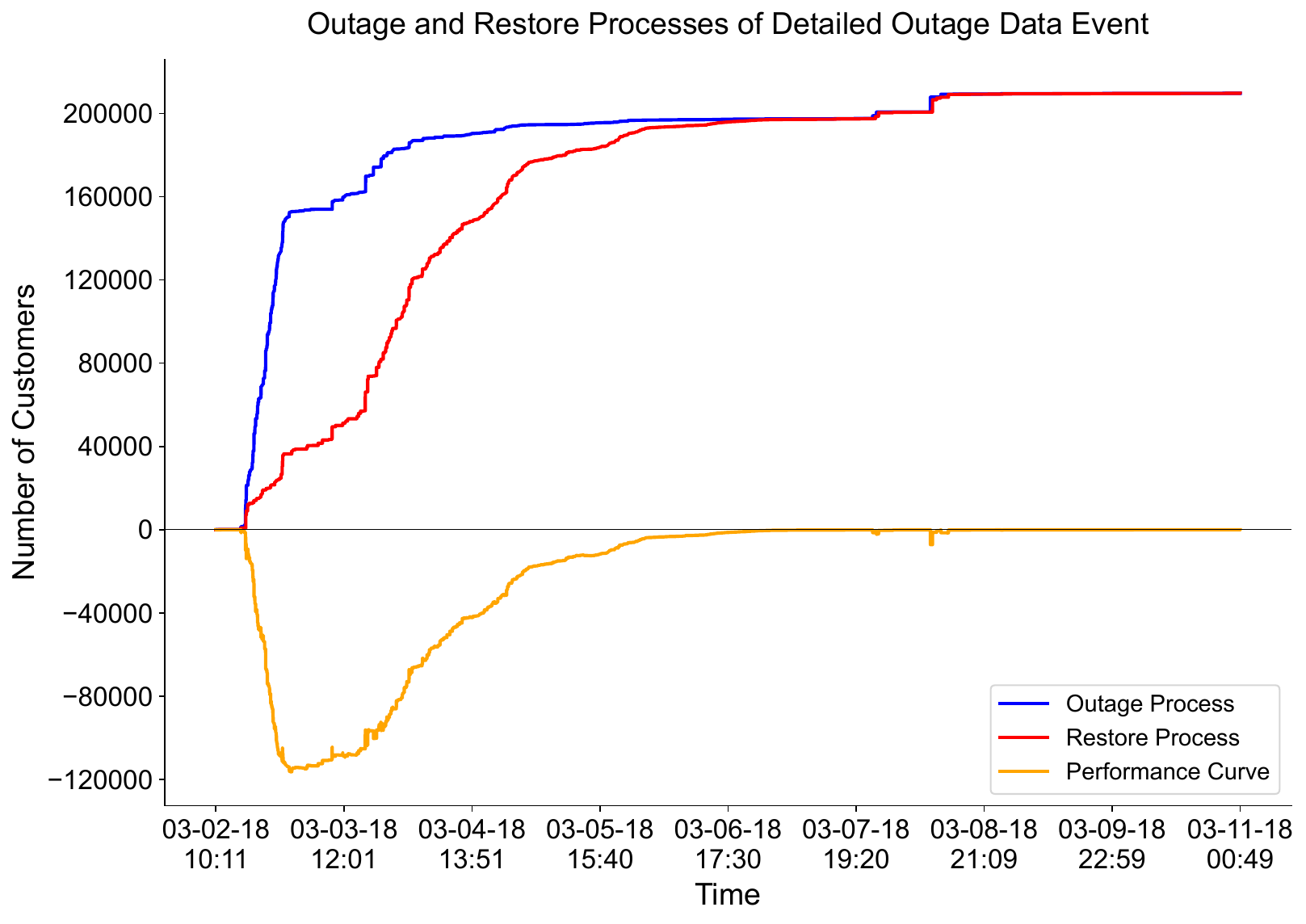}}
    \caption{Comparison of an event's outage and restore processes and performance curves calculated from EAGLE-I data and detailed outage data.}
    \label{fig:eventComparison_1}
\end{figure}

Figure \ref{fig:eventComparison_1} and Table~\ref{tab:eventMetricsComparison_1} compare the performance curves and metrics of an event extracted from EAGLE-I data and the same event extracted from the detailed outage data. 
There is a general resemblance between the two performance curves, indicating that EAGLE-I has a reasonable correspondence to the detailed outage data. This also shows that the events detected from EAGLE-I data using the method discussed in Section~\ref{sec:Events} match the events in the detailed outage data.
However, detailed comparison of the curves and the metrics shows important nuances:
Because the EAGLE-I data doesn't track outages but instead tracks customers at 15-minute intervals, the step increments in the EAGLE-I event's outage process differ significantly from those in the detailed data event. Therefore, the number of outages in an event can't be reliably estimated from the EAGLE-I data, and the `EAGLE-I Outages' introduced in Section~\ref{sec:Terminology} are not a good estimate of the actual number of outages in an event, as evident in the results in Table~\ref{tab:eventMetricsComparison_1}. 
The other notable difference lies in the time-related metrics, i.e., event duration, outage/restore process duration, time to first restore, and customer hours.
This is due to the 15-minute resolution of the EAGLE-I data and the data cleaning challenges discussed in Section~\ref{sec:DataCleaning}. 

\begin{table}[hbpt]
\caption{Comparison of an event's metrics from EAGLE-I and Detailed Outage Data (Times are in UTC)} 
\label{tab:eventMetricsComparison_1}
\centering
\begin{tabular}{l c c}
& EAGLE-I & Detailed Data \\ \hline
Event Start Time                    & 03-02-2018 15:30   & 03-02-2018 10:11 \\
Event End Time                      & 03-10-2018 06:30   & 03-11-2018 00:49  \\
Event Duration                      & 183.0 hours        &  206.62 hours\\
Outage Process Duration             & 179.5 hours  &  203.15 hours\\
Restore Process Duration            & 181.75 hours  &  201.80 hours\\
Time to First Restore               & 1.25 hours  & 4.82 hours\\
Nadir (customers)                   & 103060  & 116277  \\
Customer Hours                      & 3633439  & 4487287  \\
Total Outages                       & N/A  & 2211 \\
Total EAGLE-I Outages               & 249  & N/A  \\
\end{tabular}
\end{table}

We also note that the time range of the event shown in Fig.~\ref{fig:eventComparison_1} overlaps with two Nor'easters: Riley and Quinn.
Riley occurred from March 1 to 3, 2018 with peak winds and coastal flooding on March 2. Wind gusts up to 93 mph were recorded in Barnstable.
Quinn occurred from March 6 to 8, 2018. It caused heavy snow, particularly near Boston. However, Barnstable was not affected drastically, which is also evident from the small increase in interrupted customers near March 8 in both plots in Fig.~\ref{fig:eventComparison_1}.

\begin{figure}[htbp]
    \centering
    \subfloat{\includegraphics[width=1.0\linewidth]{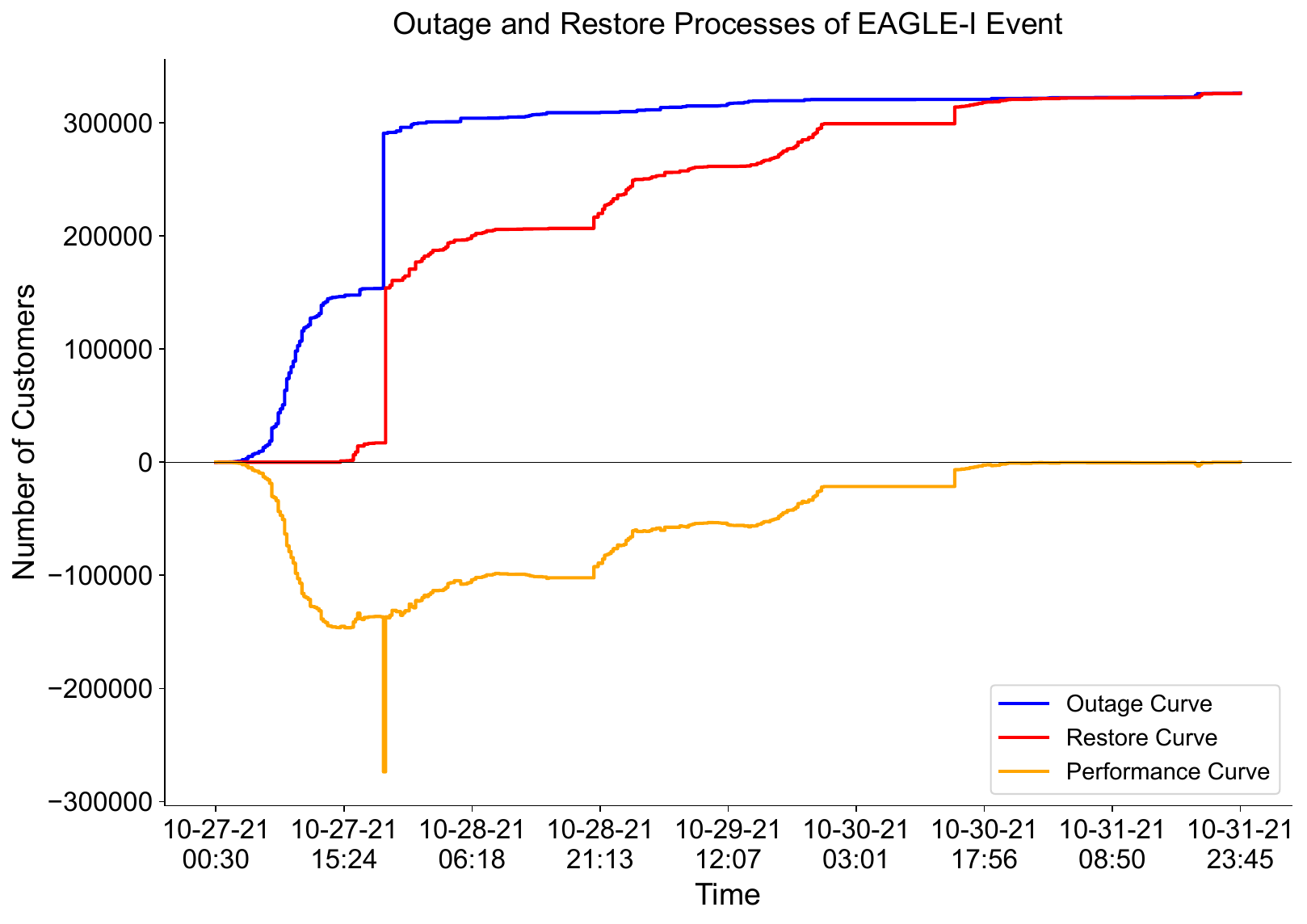}}
    \\
    \subfloat{\includegraphics[width=1.0\linewidth]{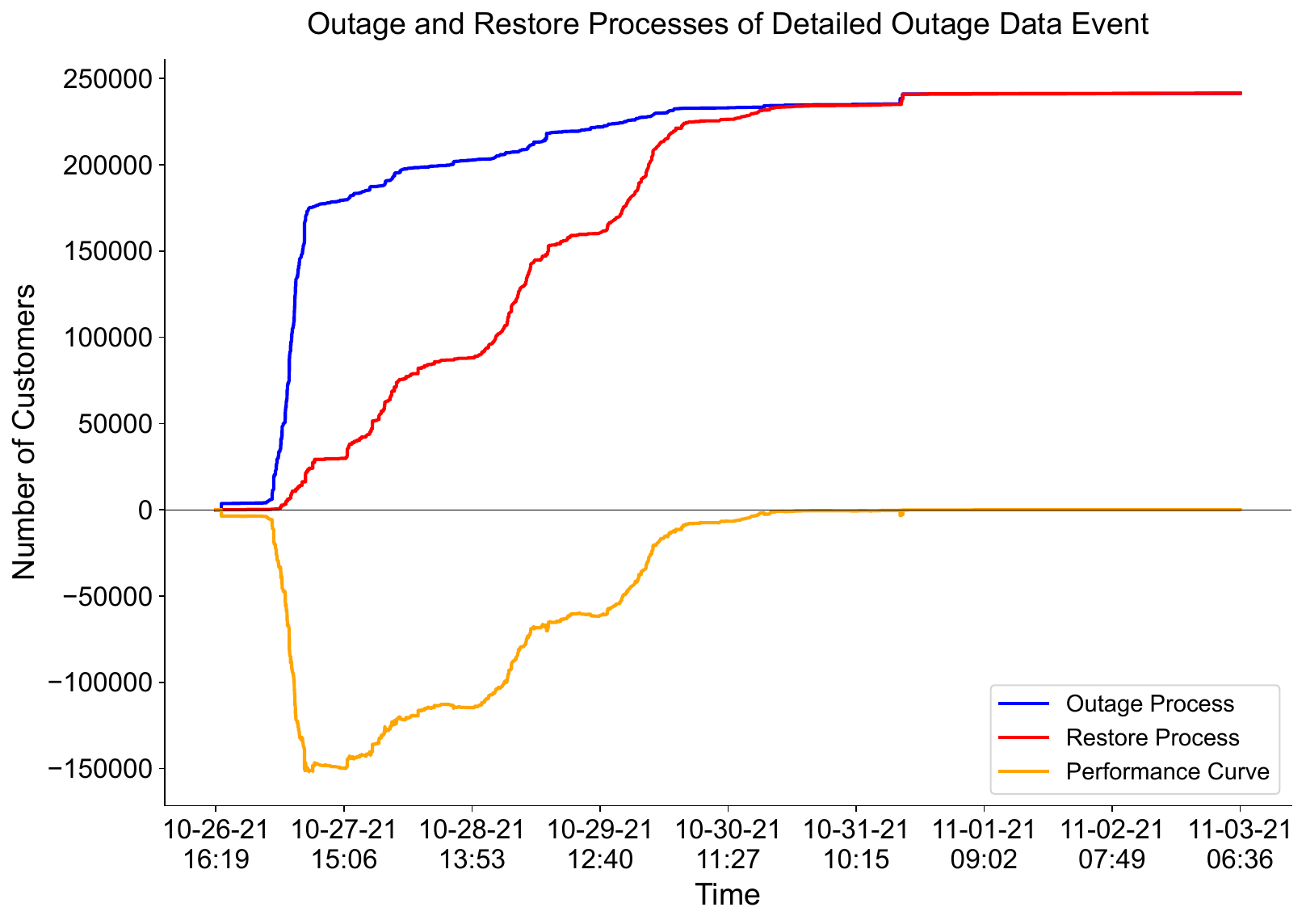}}
    \caption{Comparison of another event's outage and restore processes and performance curves calculated from EAGLE-I data and detailed outage data.}
    \label{fig:eventComparison_2}
\end{figure}

Figure \ref{fig:eventComparison_2} and Table~\ref{tab:eventMetricsComparison_2} show the comparison of another event taken from the EAGLE-I data and the detailed outage data. 
In the previous example, we saw good visual alignment between the event processes in the EAGLE-I data and the detailed outage data, but that is not the case here. 
There is a clear difference at the nadir, due to a brief spike in the number of customers in the EAGLE-I data. That spike appears to be a data artifact because it is not present in the actual data and the total population of Barnstable County is 232,449 whereas the spike is 273,634 customers.
If the event processes are not visualized, such data artifacts will yield incorrect event metric results, just like the 80\% nadir difference in this example.

\begin{table}[hbpt]
\caption{Comparison of another event's metrics from EAGLE-I and Detailed Outage Data (Times are in UTC)} 
\label{tab:eventMetricsComparison_2}
\centering
\begin{tabular}{l c c}
& EAGLE-I & Detailed Data \\ \hline
Event Start Time                    & 10-27-2021 00:30   & 10-26-2021 16:19 \\
Event End Time                      & 10-31-2021 23:45   & 11-03-2021 06:36  \\
Event Duration                      & 119.25 hours   &  182.29 hours\\
Outage Process Duration             & 118.5 hours  &  176.60 hours\\
Restore Process Duration            & 118.25 hours  & 180.81 hours \\
Time to First Restore               & 1.0 hours  &  1.48 hours \\
Nadir (customers)                   & 273634  & 151892 \\
Customer Hours                      & 6130188  & 6793118 \\
Total Outages                       & N/A  & 2610 \\
Total EAGLE-I Outages               & 172  & N/A  \\
\end{tabular}
\end{table}

Despite the differences discussed between the EAGLE-I data and the detailed outage data, we note that the EAGLE-I data can still be reasonably used for resilience analysis, as resilience events are large events in which such differences become less significant.
 
\section{Comparison of EAGLE-I Data with Energy Information Administration Reports}\label{sec:EIAcomparison}

The Energy Information Administration collects and publishes an Annual Electric Power Industry Report that draws on data from distribution utilities, including demand response, pricing, metering, and more \cite{EIA}. This is publicly available and used for both regulatory purposes and for researchers to analyze utility data. This provides us with key data to compare and contrast with the EAGLE-I dataset, as EIA data comes directly from utilities themselves, whereas EAGLE-I takes outage data from their websites.

The datasets of interest for comparison to EAGLE-I are Reliability, and Service Territory, along with the Major Disturbances and Unusual Occurrences archive \cite{eia_major_disturbances_archive} which is sourced from Form OE-417 \cite{doe417}. 

\subsection{Reliability Comparison}
We start by comparing EIA's Reliability dataset. The reliability dataset reports System Average Interruption Duration Index (SAIDI) and System Average Interruption Frequency Index (SAIFI) for qualifying utilities, which represent the average duration and frequency of outages a customer may experience each year. Notably, these metrics can also be calculated using the EAGLE-I dataset. Although the majority of this work focuses on resilience-related analysis using the EAGLE-I dataset, comparing its reliability scores with those from the EIA dataset provides a means of validating our data processing and identifying gaps in the EAGLE-I data. These reliability scores are reported for both including major event days and excluding them. We use scores that include major event days, since we lack a method to distinguish them in the EAGLE-I dataset. 

To perform this comparison, we calculate SAIDI and SAIFI for the EAGLE-I dataset. For the $i$-th outage, we determine $U_i$, the duration of said outage, and $N_i$, the number of customers in that outage. SAIDI is calculated by multiplying $U_i$ and $N_i$ for each outage in a given year, then dividing the result by $N_T$, the number of customers served by that area (taken from the 2024 EAGLE-I data). 
This gives the total outage duration across every customer in the system during that year.
SAIFI is calculated by dividing the sum of $N_i$ by $N_T$, giving the annual frequency of outages a typical customer experiences.

\begin{equation}
{\rm SAIDI}=\sum{\frac{U_i\times N_{i}}{N_{T}}}
\end{equation}

\begin{equation}
{\rm SAIFI}=\sum{\frac{N_{i}}{N_{T}}}
\end{equation}

Next, we must convert EAGLE-I's county-level reliability scores to the utility level. Using EIA's Service Territory dataset as a reference, we collect the utilities serving each county; then we take each county served by that utility and average the calculated SAIDI and SAIFI scores. 
If the utility serves only one county, we simply use the SAIDI and SAIFI scores of that county for that utility. 
Note that this is not an entirely foolproof method, as we do not have insight into the percentage of customers in a county who are served by that utility. There may be multiple utilities servicing the same county, and we cannot directly attribute an increase or decrease of reliability to a specific utility.

\begin{figure}[htb]
    \centering
    \includegraphics[width=1\linewidth]{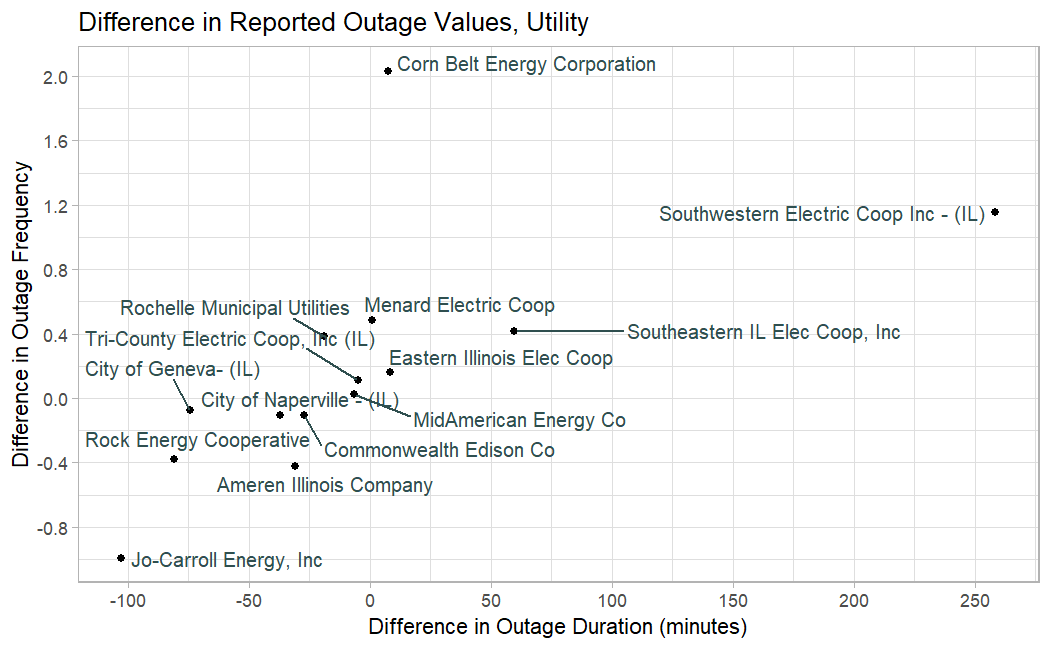}
    \caption{Comparison of Reliability Metrics between EAGLE-I and EIA Data}
    \label{fig:eia_eagle_i_reliability}
\end{figure}

Finally, after the aggregation process, we can compare EIA reliability scores to those of EAGLE-I. As a case study, we show the utilities servicing the state of Illinois with their 2022 reliability metrics. As seen in Fig.~\ref{fig:eia_eagle_i_reliability}, the validation of EAGLE-I and EIA is varied. In general, it seems that EAGLE-I neither overestimates nor underestimates consistently for either SAIDI or SAIFI. EAGLE-I may overestimate in the sense that many outage reports could stem from individual responsibility of a customer (i.e., a household electricity failure), or customer switch-offs due to neglect to pay the power bill, neither of which a utility would report in their reliability scores. EAGLE-I may underestimate in times when websites are down, or simply with data gaps in a county.

Interestingly, as indicated by the somewhat linear trend in the figure, the inaccuracy appears to be at the same rate for both SAIDI and SAIFI. 
A shared multiplicative error points to the denominator ($N_T$, coverage, or county-to-utility mapping), which affects both indices equally.
Another interesting trend in this figure is that the three investor-owned utilities - MidAmerican Energy, Commonwealth Edison, and Ameren Illinois - have tracked the EAGLE-I data more closely than public or co-op utilities. This may be due to effects averaging out in larger samples, or to many of these smaller utilities not reporting to EAGLE-I due to a lack of an outage API or less automated technology. We cannot draw general firm conclusions since this analysis is based on only one state, but it provides interesting insights nonetheless.

\subsection{Major Events Comparison}

The Major Disturbances and Unusual Occurrences archive lists all major outage events in the U.S. that are considered unusual and/or affect more than 50,000 customers, with their magnitude in customers/kilowatts, cause, duration, and location (by city, county, or state).
Notably, data handling for the EIA dataset is challenging. Often, the formatting changes, values are unknown or missing, and the affected area can be reported by state, county, utility, or ISO region. Additionally, because this is a static customer count rather than a time series, we cannot calculate metrics such as customer-hours. 

\begin{figure}[htb]
    \centering
    \includegraphics[width=1\linewidth]{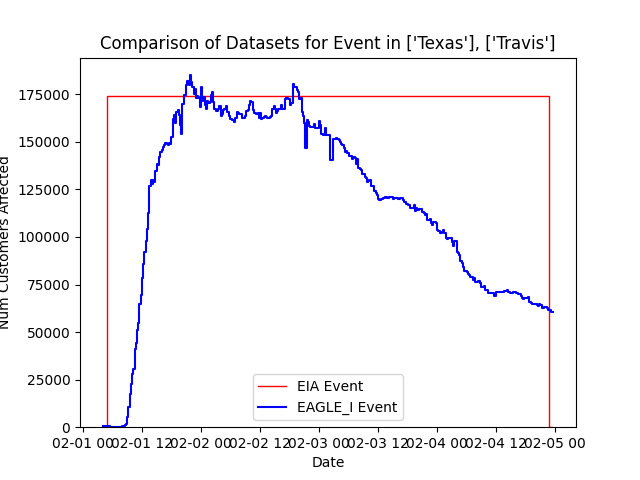}
    \caption{Customers out in Travis County, TX, during the February 2023 ice storm. EAGLE-I time series is shown as blue curve and the red curve shows the reported magnitude and start and end time as per the EIA/OE-417 record}
    \label{fig:eventExample}
\end{figure}

As a case study, we investigate events from 2023. These are filtered to include only EIA events that report a customer-affected magnitude and have identifiable timestamps (which subsequently filters out the majority of events). The overlap between EIA and EAGLE-I events can then be found. 
An example event in Fig.~\ref{fig:eventExample} shows that the magnitude of the event as per the EAGLE-I data and EIA data agrees. The EAGLE-I peak (about 185k) is within about 6\% of the EIA figure (about 174k). However, the timing of event doesn't match reasonably.
The strength of EAGLE-I data is clear as it gives the detailed event trajectory. The onset of event, the plateau of about one day, and restoration are invisible in EIA, so customer hours and restore rates need EAGLE-I.

Overall, findings are inconsistent. Often, EAGLE-I won't pick up an event reported to EIA, which can stem from either a lack of utility website, or lack of utility/county's outage reporting API or the API not updating mid-event. In other cases, EAGLE-I does identify a major event, but has a different magnitude and/or duration than EIA's reporting. 

\section{Discussion}\label{sec:discussion}
The methods in Sections~\ref{sec:DataCleaning} and \ref{sec:Events} make EAGLE-I usable for event-based resilience analysis. 
However, several modeling choices and data limitations affect how the resulting events and metrics should be used. This section discusses them and gives guidance for users of the pipeline and of the processed data \cite{wordDataset}.

\subsection{Event Detection Thresholds}
Most existing studies use event-detection and large-event thresholds set at a fixed percentage of a county's customers, such as 5\% and 25\% \cite{AbdelmalakRW22, AbdelmalakIACCESS23}. 
These thresholds are simple and express impact as the share of customers affected. 
Because counties differ in size, infrastructure and baseline outage levels, the same percentage corresponds to very different numbers of customers. 
Percentage thresholds also depend on the customer count used as the denominator. EAGLE-I does not cover all customers in every state and year (Section~\ref{sec:eagleiDataDescription}), so the same physical event can cross a percentage threshold in one year but not in another.
Thresholds must also account for the artifacts in Section~\ref{sec:DataCleaning}. A threshold at or below the floor of a stuck period detects the floor itself as an event. Flatline periods distort any percentile computed from the raw data. Any data-driven threshold should therefore be computed after the cleaning in Section~\ref{sec:DataCleaning}. 
A principled method for selecting the event-detection threshold is ongoing work.

\subsection{Customer Coverage and Data Quality}
The fraction of customers represented in EAGLE-I varies by state (Fig.~\ref{fig:state_coverage_2022}) and has grown since 2014 (Figs.~\ref{fig:county_coverage_2025} and ~\ref{fig:county_coverage_2015}). 
Event counts and impacts can therefore change over time because coverage changed, not because the power system changed. Comparisons across years or states should use the coverage history file \cite{BrelsfordSD24} to normalize by covered customers, or be restricted to periods of stable coverage.
The DQI \cite{BrelsfordSD24} combines the success rate, percent enabled, spatial precision, and customer coverage of the collection process for each FEMA region and year. 
FEMA regions are broad, so a low DQI flags a region-year without identifying the affected counties. Events and metrics from region-years with a low DQI should be interpreted with caution.

\subsection{Heuristic Choices in Data Cleaning}
Several cleaning steps rely on heuristic parameters chosen by testing data from multiple counties and states. 
Candidate data gaps are filtered with the same thresholds in every county ($d \leq 1440$ minutes, $c_b \geq 20$, $c_a \geq 2$). 
The rank metric \eqref{eq:rankMetric} is then normalized by the largest gap in each county, and the $q$-quantile is computed per county, so the selection of gaps adapts to each county's data.
The weights in \eqref{eq:rankMetric} are also heuristic. The duration term has the largest weight, so gap duration drives the selection most. 
The two customer terms separate gaps of similar duration, favoring gaps with consistent and large outage levels on both sides.
Similarly, the flatline and stuck period detectors depend on window lengths (12 hours and 24 hours, respectively) and minimum durations (3 days and 14 days). These values are chosen to avoid flagging ordinary outages, but shorter flatline and stuck periods may be missed. 
A systematic sensitivity analysis of these parameters, and validation against manually labeled data, are left for future work.
Identified gaps are filled with the last value before the gap. Linear or spline interpolation could follow the outage trajectory more closely when customer counts change quickly during a gap. 
However, interpolation adds a small step at every missing timestamp, and each step would be counted as a spurious EAGLE-I outage or restore (Section~\ref{sec:DataGaps}). Constant fill preserves the outage and restore processes, and its error in customer hours is bounded by $|c_b - c_a| \times d/60$ for each gap. Gaps longer than 24 hours are not filled and therefore end the event.

\subsection{What EAGLE-I Events Can Measure}
EAGLE-I records customers out, not individual outages. 
Customer-based metrics such as customer hours, nadir, and event duration are therefore well defined. 
Outage-based metrics are not. 
The number of EAGLE-I outages is only a lower bound on the number of actual outages, and it can be far below it (249 versus 2211 in Table~\ref{tab:eventMetricsComparison_1}).
The 15-minute sampling adds an uncertainty of about $\pm 15$ minutes to event duration and $\pm 0.25$ hours times the peak customers out to customer hours (Section~\ref{sec:uncertainties} and \ref{sec:metrics}). These errors are small for large events but can be significant for small ones. 
Brief spikes in the data can also distort single-value metrics such as the nadir, as in Table~\ref{tab:eventMetricsComparison_2}. 
Plotting the outage and restore processes of each event, and checking the nadir against the county's total customers, helps catch such artifacts.
Reliability indices computed from EAGLE-I depend on the county-to-utility mapping and on coverage (Section~\ref{sec:EIAcomparison}). They can indicate broad patterns, but they are not a substitute for indices reported by utilities.

\subsection{Spatial Heterogeneity Within Events}
Multi-county events formed with both time and location (Fig.~\ref{fig:timeAndLocationEventExample}) can show large differences in impact between neighboring counties. 
These differences may reflect regional variation in infrastructure, exposure to weather, or network topology, and could inform regional resilience planning. 
However, they may also reflect differences in customer coverage or data quality between counties. 
Users should therefore check the coverage of each county before interpreting spatial patterns within an event. A systematic analysis of such patterns is a direction for future work.

In summary, the processed EAGLE-I data are best suited to customer-based metrics of large events in regions and years with high coverage and data quality. Results for small events, outage counts, and region-years with low coverage or DQI should be interpreted with caution.

\section{Conclusion}\label{sec:conclusions}
This paper presented an end-to-end pipeline that turns raw EAGLE-I outage data into resilience events and event-level metrics. 
EAGLE-I is publicly available, covers nearly all U.S. counties at 15-minute resolution, and is updated every year. These properties make it the most practical public source for systematic resilience analysis. 
However, its raw data cannot be used directly to define events.

We documented the main data problems and their fixes. 
Zero-valued and missing records make up 5.4\% of the data from 2014 to 2025. 
Column names change across years, and some timestamps are invalid or duplicated. 
Missing records during large events fragment them into smaller events, so we proposed a ranking metric that uses the outage levels around a gap and its duration to identify and fill collection gaps. 
We also identified two artifacts not addressed in prior work. In flatline periods a county reports a frozen value, and in stuck periods it never reports fewer than a fixed number of customers. 
In Illinois, stuck floors of 2 to 5 customers last for more than 1,000 days in several counties.

We then extracted county events and grouped them into multi-county events using both time and location. In the Iowa example, a time-only event spanning 40 counties split into 34 events, and the largest one matched the footprint of the storm reports. 
Comparisons with detailed utility outage data and EIA reports showed where EAGLE-I can be relied on. 
For large events, the performance curves match the detailed data in shape, and customer hours agree within about 10\% to 20\%. 
In contrast, the number of outages cannot be recovered from EAGLE-I: 249 EAGLE-I outages corresponded to 2211 actual outages in one event. 
Brief spikes can distort metrics such as the nadir, and SAIDI and SAIFI derived from EAGLE-I show no consistent bias against utility reports.

Together, these methods turn more than a decade of county-level outage snapshots into a consistent record of resilience events across the United States. 
Such a record supports questions that data from a single utility cannot answer. 
Examples include: How quickly do different regions recover from similar storms? 
Is restoration getting faster over time, in a region or nationwide? 
How do outage impacts relate to weather hazards and to the vulnerability of the communities affected? 
Future work will develop a principled method for selecting the event-detection threshold and analyze the sensitivity of the results to the heuristic parameters.

\section{Data Availability}
Event-resolved EAGLE-I data, cleaned using the methods explained in this paper, spatially and temporally aligned with weather data are published as WORD: Weather-Outage Resilience Dataset \cite{wordDataset}. The dataset also contains resilience metrics and weather statistics calculated for each event.
The relevant code that implements the methods is available in an open-source GitHub repository at \url{https://github.com/arslangit1/eagleiDataProcessor}.

\printbibliography 

@ARTICLE{AbdelmalakIACCESS23,
  author={Abdelmalak, Michael and Cox, Jordan and Ericson, Sean and Hotchkiss, Eliza and Benidris, Mohammed},
  journal={IEEE Access}, 
  title={Quantitative Resilience-Based Assessment Framework Using {EAGLE-I} Power Outage Data}, 
  year={2023},
  volume={11},
  number={},
  pages={7682-7697},
  doi={10.1109/ACCESS.2023.3235615}
}

@INPROCEEDINGS{AbdelmalakRW22,
  author={Abdelmalak, Michael and Ericson, Sean and Cox, Jordan and Ben-Idris, Mohammed and Hotchkiss, Eliza},
  booktitle={Resilience Week}, 
  title={A Power Outage Data Informed Resilience Assessment Framework}, 
  year={2022},
  volume={},
  number={},
  pages={1-6},
  doi={10.1109/RWS55399.2022.9984016}}

@misc{doe417,
  author       = {{U.S. Department of Energy}},
  title        = {{DOE-417 Electric Emergency Incident and Disturbance Report}},
  url          = {https://doe417.pnnl.gov/},
  howpublished = {\url{https://doe417.pnnl.gov/}},
  note         = {Accessed: Dec. 1, 2026}
}

@ARTICLE{LeeIACCESS24,
  author={Lee, Sangkeun Matthew and Chinthavali, Supriya and Bhusal, Narayan and Stenvig, Nils and Tabassum, Anika and Kuruganti, Teja},
  journal={IEEE Access}, 
  title={Quantifying the Power System Resilience of the {US} Power Grid Through Weather and Power Outage Data Mapping}, 
  year={2024},
  volume={12},
  number={},
  pages={5237-5255},
  doi={10.1109/ACCESS.2023.3347129}}

@article{BrelsfordSD24,
  title={A dataset of recorded electricity outages by {United States} county 2014--2022},
  author={Brelsford, Christa and Tennille, Sarah and Myers, Aaron and Chinthavali, Supriya and Tansakul, Varisara and Denman, Matthew and Coletti, Mark and Grant, Joshua and Lee, Sangkeun and Allen, Karl and others},
  journal={Scientific Data},
  volume={11},
  number={1},
  pages={271},
  year={2024},
  publisher={Nature Publishing Group UK London}
}

@article{TaylorEnergyReports23,
title = {Community power outage prediction modeling for the {Eastern United States}},
journal = {Energy Reports},
volume = {10},
pages = {4148-4169},
year = {2023},
issn = {2352-4847},
doi = {https://doi.org/10.1016/j.egyr.2023.10.073},
url = {https://www.sciencedirect.com/science/article/pii/S2352484723015093},
author = {William O. Taylor and Diego Cerrai and David Wanik and Marika Koukoula and Emmanouil N. Anagnostou}
}

@ARTICLE{WatsonIEEEAccess24,
  author={Watson, Peter L. and Pasqualini, Donatella and Anagnostou, Emmanouil},
  journal={IEEE Access}, 
  title={A Data-Driven Decision Support Tool for Anticipating Tropical Storm Impacts to the {United States} Power Grid}, 
  year={2024},
  volume={12},
  number={},
  pages={112905-112923},
  doi={10.1109/ACCESS.2024.3442768}
}

@article{sakiScientificReports25,
  title={A multi-year analysis of the impact of heatwaves and compound weather events on power outages},
  author={Saki, Shah and Sofia, Giulia and Kar, Bandana and Anagnostou, Emmanouil},
  journal={Scientific Reports},
  volume={15},
  number={1},
  pages={30846},
  year={2025},
  publisher={Nature Publishing Group UK London}
}

@misc{LsrIEM,
  author       = {{Iowa State University}},
  title        = {{Iowa Environmental Mesonet: Archived Local Storm Reports}},
  howpublished = {\url{https://mesonet.agron.iastate.edu/request/gis/lsrs.phtml}},
}

@techreport{EIA,
    title = {Annual Electric Power Industry Report, Form {EIA}-861 detailed data files},
    institution = {Energy Information Administration},
    year = {2025},
    url={https://www.eia.gov/electricity/data/eia861/},
    howpublished = {\url{https://www.eia.gov/electricity/data/eia861/}}
}

@article{LiArxiv25,
      title={Quantifying the Social Costs of Power Outages and Restoration Disparities Across Four {U.S.} Hurricanes}, 
      author={Li, Xiangpeng and Ma, Junwei and Li, Bo and Mostafavi, Ali},
      journal={arXiv preprint arXiv:2509.02653},
      year={2025}
}

@article{PianskyArxiv25,
  title={Evaluating Undergrounding Decisions for Wildfire Ignition Risk Mitigation across Multiple Hazards},
  author={Piansky, Ryan and Molzahn, Daniel K and Jackson, Nicole D and Skolfield, J Kyle},
  journal={arXiv preprint arXiv:2506.06575},
  year={2025}
}

@article{ShuaiEST25,
    author = {Shuai, Hang and Chen, Chien-Fei and Sovacool, Benjamin and Sumkhuu, Suzanna and Shen, Zhenglai},
    title = {Electric Power Reliability, Energy Burdens, and Climate Change Beliefs in the {United States}},
    journal = {Environmental Science \& Technology},
    volume = {59},
    number = {50},
    pages = {27206-27221},
    year = {2025},
    month = {12},
    issn = {0013-936X},
    doi = {10.1021/acs.est.5c09116},
    url = {https://doi.org/10.1021/acs.est.5c09116},
    eprint = {https://pubs.acs.org/esthag/article-pdf/59/50/27206/41057368/es5c09116.pdf},
}

@article{StanishevskaArxiv25,
  title={Early-Warning of Thunderstorm-Driven Power Outages with a Two-Stage Machine Learning Model},
  author={Stanishevska, Iryna},
  journal={arXiv preprint arXiv:2510.03959},
  year={2025}
}

@article{USECPO_Dataset,
  author={She, Buxin and Adetola, Veronica and Yun, Ji Young},
  journal={IEEE Data Descriptions}, 
  title={Descriptor: {{U}nited {S}tates {E}vent-{C}orrelated {P}ower {O}utage {D}ataset ({USECPO})}}, 
  year={2025},
  volume={2},
  number={},
  doi={10.1109/IEEEDATA.2025.3598229}
}

@article{RahmanERC25,
  title={Characteristics of power outages from compound weather extremes in {F}lorida},
  author={Rahman, Mohammad Siddiqur and Wahl, Thomas and Nagaraj, Meghana and Enr{\'\i}quez, Alejandra R},
  journal={Environmental Research: Climate},
  volume={4},
  number={3},
  pages={035008},
  year={2025},
  publisher={IOP Publishing}
}

@article{leeIEEEaccess25,
  title={A Near-Real-Time Model for Predicting Electricity Disruptions in {T}exas During Winter Storms},
  author={Lee, Jangjae and Lee, Sangkeun and Chinthavali, Supriya and Paal, Stephanie},
  journal={IEEE Access},
  year={2025},
  publisher={IEEE}
}

@INPROCEEDINGS{BhusalPMAPS24,
  author={Bhusal, Narayan and Chinthavali, Supriya and Carvalhaes, Thomaz and Lee, Sangkeun Matthew and Ahmad, Nasir and Tabassum, Anika and Stenvig, Nils and Kuruganti, Teja},
  booktitle={2024 18th International Conference on Probabilistic Methods Applied to Power Systems (PMAPS)}, 
  title={Analysis of Historical Power Outages of the {United States} and the National Risk Index}, 
  year={2024},
  volume={},
  number={},
  pages={1-6},
  doi={10.1109/PMAPS61648.2024.10667301}
}

@inproceedings{bhusalPESGM24,
  title={Historical power outages of the {United States} and the social vulnerability index},
  author={Bhusal, Narayan and Chinthavali, Supriya and Tabassum, Anika and Lee, Sangkeun Matthew and Carvalhaes, Thomaz and Ahmad, Nasir and Stenvig, Nils and Kuruganti, Teja},
  booktitle={2024 IEEE Power \& Energy Society General Meeting (PESGM)},
  pages={1--5},
  year={2024},
  organization={IEEE}
}

@inproceedings{singhSIGSPATIAL23,
  title={Spatiotemporal variability of electric system reliability metrics},
  author={Singh, Nagendra and Omitaomu, Olufemi A},
  booktitle={Proceedings of the 1st ACM SIGSPATIAL International Workshop on Advances in Urban-AI},
  pages={81--84},
  year={2023}
}

@inproceedings{leeIRI25,
  title={Evaluating Multi-Weather Impacts on the {US} Power Grid Reliability},
  author={Lee, Sangkeun Matthew and Chinthavali, Supriya and Bhusal, Narayan and Lebakula, Viswadeep and Morris, Jacob and Iyer, Giri},
  booktitle={2025 IEEE International Conference on Information Reuse and Integration and Data Science (IRI)},
  pages={55--60},
  year={2025},
  organization={IEEE}
}

@inproceedings{cruzBIGDATA23,
  title={Exploring power outage prediction using weather and socioeconomic data in the southeastern part of the {United States}},
  author={Cruz, Ethan and Munasinghe, Thilanka},
  booktitle={2023 IEEE International Conference on Big Data (BigData)},
  pages={6138--6142},
  year={2023},
  organization={IEEE}
}

@article{stevensPIE25,
  title={Shedding light on inequities of power outages through data transparency},
  author={Stevens, Kelly A and Aksha, Sanam K and Rahman, Mohammad Siddiqur and Trader, Elizabeth and Longenecker, Herbert and Entress, Rebecca and Wahl, Thomas and Emrich, Christopher and Davis, Kristopher O},
  journal={Progress in Energy},
  volume={7},
  number={3},
  pages={033003},
  year={2025},
  publisher={IOP Publishing}
}

@inproceedings{BaembitovTPEC26,
  title={Load Prediction Considering Forced Outages},
  author={Baembitov, Rashid and Safdarian, Farnaz and Snodgrass, Jonathan and Overbye, Thomas J},
  booktitle={2026 Texas Power and Energy Conference (TPEC)},
  month={2},
  year={2026}
}

@inproceedings{koobSIGSPATIAL25,
  title={Data-Driven Clustering and Classification of Outage Patterns with Insights into their Links to Extreme Events},
  author={Koob, Benjamin and Stipek, Clinton and Sorokine, Alexandre and Mneimneh, Mohamed and Singh, Nagendra},
  booktitle={Proceedings of the 3rd ACM SIGSPATIAL International Workshop on Advances in Urban-AI},
  pages={17--26},
  year={2025}
}

@inproceedings{cantorPESIM26,
  title={Data-Driven Forward-Looking Risk Assessment for Regional Energy Security Planning},
  author={Cantor, Ethan and Eckert, Lauren and Li, Jie},
  booktitle={2026 IEEE PES International Meeting (PES IM)},
  pages={1--5},
  year={2026},
  organization={IEEE}
}

@article{ahmadSALEDI26,
      title={Quantifying resilience for distribution system customers with {SALEDI}}, 
      author={Arslan Ahmad and Ian Dobson},
      year={2026},
      eprint={2602.07684},
      archivePrefix={arXiv},
      journal={arXiv},
      note={arXiv:2602.07684},
      primaryClass={eess.SY},
      url={https://arxiv.org/abs/2602.07684}, 
}

@online{eia_major_disturbances_archive,
  author  = {{U.S. Energy Information Administration (EIA)}},
  title   = {Major Disturbances and Unusual Occurrences Archive},
  url     = {https://www.eia.gov/electricity/data/disturbance/disturb_events_archive.html},
  howpublished     = {\url{https://www.eia.gov/electricity/data/disturbance/disturb_events_archive.html}},
  urldate = {2026-11-29},
  note    = {{U.S. Energy Information Administration (EIA)}}
}

@ARTICLE{AhmadAccess26,
  author={Ahmad, Arslan and Dobson, Ian},
  journal={IEEE Access}, 
  title={Extracting Resilience Events From Utility Outage Data Based on Overlapping Times and Locations}, 
  year={2026},
  volume={14},
  number={},
  pages={150731-150743},
  doi={10.1109/ACCESS.2026.3738512}
}

@ARTICLE{CarringtonPS21,
  author={Carrington, Nichelle'Le K. and Dobson, Ian and Wang, Zhaoyu},
  journal={IEEE Transactions on Power Systems}, 
  title={Extracting Resilience Metrics From Distribution Utility Data Using Outage and Restore Process Statistics}, 
  year={2021},
  volume={36},
  number={6},
  pages={5814-5823},
  doi={10.1109/TPWRS.2021.3074898}
}

@book{BillintonBook,
  title={Reliability evaluation of power systems},
  author={Billinton, Roy and Allan, Ronald N.},
  year={1996},
  publisher={Springer Science \& Business Media}
}

@article{wordDataset,
title = {{WORD: Weather-Outage Resilience Dataset}}, 
url = {https://par.nsf.gov/biblio/10688561}, 
DOI = {10.21227/gbzk-kx76}, 
journal = {}, 
publisher = {IEEE DataPort}, 
year={2026},
note = {Available at: \url{https://par.nsf.gov/biblio/10688561}},
author = {Wertz, Charlotte and Ahmad, Arslan and Adhikari, Apsara}
}

@misc{ClimateCentral24,
author       = {{Climate Central}},
title        = {Weather-Related Power Outages Rising},
howpublished = {Climate Central report},
month        = apr,
year         = {2024},
url          = {\url{https://www.climatecentral.org/report/weather-related-power-outages-rising}},
note         = {\url{https://www.climatecentral.org/report/weather-related-power-outages-rising}. Accessed: Dec. 1, 2026}
}

@techreport{EOP13Resilience,
author      = {{Executive Office of the President}},
title       = {Economic Benefits of Increasing Electric Grid Resilience to Weather Outages},
institution = {President's Council of Economic Advisers and U.S. Department of Energy, Office of Electricity Delivery and Energy Reliability},
address     = {Washington, DC, USA},
month       = aug,
year        = {2013},
url         = {\url{https://www.energy.gov/sites/prod/files/2013/08/f2/Grid%20Resiliency%20Report_FINAL.pdf}},
note        = {\url{https://www.energy.gov/sites/prod/files/2013/08/f2/Grid\%20Resiliency\%20Report_FINAL.pdf}. Accessed: Dec. 1, 2026}
}

\noindent 
Disclaimer: This report was prepared as an account of work sponsored in part by an agency of the United States Government. Neither the United States Government nor any agency thereof, nor any of their employees, makes any warranty, express or implied, or assumes any legal liability or responsibility for the accuracy, completeness, or usefulness of any information, apparatus, product, or process disclosed, or represents that its use would not infringe privately owned rights. Reference herein to any specific commercial product, process, or service by trade name, trademark, manufacturer, or otherwise does not necessarily constitute or imply its endorsement, recommendation, or favoring by the United States Government or any agency thereof. The views and opinions of authors expressed herein do not necessarily state or reflect those of the United States Government or any agency thereof.
\end{document}